\documentclass[12pt]{article}
\usepackage[utf8]{inputenc}
\usepackage[T1]{fontenc}
\usepackage[affil-it]{authblk}
\usepackage[margin=1in]{geometry}
\usepackage{natbib}
\usepackage{amsmath}
\usepackage{booktabs}
\usepackage{array}
\usepackage{placeins}
\usepackage{newpxtext,newpxmath}
\usepackage[hidelinks]{hyperref}
\title{\textbf{A Credible ATT for Staggered Difference-in-Differences}}
\author{Parush Arora\thanks{Department of Economics, Ashoka University.}}
\date{}

\begin{document}
\maketitle

\begin{abstract}
\noindent Difference-in-differences relies on parallel trends, which often fails to hold exactly. In staggered designs, where
cohorts adopt treatment at different dates, the assumption is often more believable for some cohorts than for others. This difference plays no role in the
average treatment effect on the treated (ATT), which weights cohorts by their size. We propose the credible ATT, which makes it part of the
definition. The result is a causal effect for a population
that includes every cohort but leans towards those that tend to stay closer to parallel trends. We estimate it with a Bayesian model that learns from the pre-trends of all cohorts how far each one tends to
depart from parallel trends. In simulations where cohorts differ in credibility, the interval for the credible ATT is shorter than the one for the ATT, and it is
reliable as long as violations after treatment resemble those before. In an application to fracking in the United States, the ATT
shows a clear rise in local population of 0.7\% on average over the first three years, while the credible ATT is 0.3\% and its interval includes zero.
\end{abstract}

\bigskip
\noindent\textbf{Keywords:} difference-in-differences, staggered adoption, parallel trends, pre-trends, Bayesian
hierarchical model.

\bigskip
\noindent\textbf{JEL Codes:} C11, C21, C23.

\newpage

\section{Introduction}

Difference-in-differences relies on parallel trends, the assumption that treated and comparison units would have moved in
parallel without treatment. In staggered designs treated units adopt at different dates and form cohorts, and the assumption
is often easier to believe for some cohorts than for others. The average treatment effect on the treated (ATT) is
defined without reference to parallel trends. It weights cohorts by their size, and the assumption enters when the ATT is
estimated. A large cohort with a poor pre-trend can then dominate both the estimate and its uncertainty. Credibility is also hard to judge one cohort at a time. In a panel that starts in 2000, the cohort
treated in 2003 has only two pre-treatment changes from which to judge its trend, while the cohort treated in 2010 has nine.

A growing literature measures how far parallel trends may fail. \citet{rambachan2023} bound the violation after treatment
using the violations seen before it. \citet{leavitt2021} and \citet{kwonroth2024} treat the violation as random and use
pre-trends to learn how large it is likely to be, and \citet{harmon2026} extend this idea to staggered designs by averaging
the cohorts first. \citet{liu2026} works cohort by cohort and develops worst-case bounds anchored to each cohort. These
papers take the target as given, while \citet{arora2026} change it by keeping only the cohorts with credible pre-trends.

This paper uses every cohort in proportion to its credibility and reports an interval that reflects what
pre-trends can and cannot tell us. We propose to bring parallel trends into the definition of the parameter. The credible ATT is an average of the same cohort
effects as the ATT, but the weight of each cohort depends on how well parallel trends holds for it. We divide the number of treated units
in each cohort by the variance of its yearly violations of parallel trends. If the violations of one cohort are typically twice as large
as those of another, each of its treated units counts one quarter as much. This follows the familiar rule of giving more weight to precise
estimates, with credibility in the place of precision.

When all cohorts are equally credible, the credible ATT equals the ATT. Otherwise the two answer different questions. The ATT is the
effect for a treated unit drawn at random. The credible ATT is the effect for
a treated unit drawn with a higher chance from cohorts whose trends are easier to defend. It draws on every cohort and describes the effect where the evidence is most believable. It is a different
parameter and not a more precise estimate of the ATT, and the two agree when effects are unrelated to credibility.

The weights depend on how large the violations in each cohort typically are. We treat yearly violations as draws from a process that is
stable over time, and a cohort is more credible when a typical draw is smaller. Pre-trends show only a few of these draws, so the
weights have to be estimated and remain uncertain even in large samples. We therefore estimate the credible ATT with a Bayesian model of
the violations themselves. The violation in each cohort has a part shared by all cohorts at the same time from treatment and a part of
its own. The sizes of both parts are learned
jointly from the pre-trends of all cohorts, so the 2003 cohort in the example can draw on the 2010 cohort. The model starts from an even chance that all cohorts are equally credible, so the weights move away
from cohort sizes only as far as the pre-trends support it.

Each draw from the posterior gives a size of violations for every cohort, which sets the weights, and a possible violation, which is
removed from that cohort's estimate. Averaging the results with these weights gives one draw of the credible ATT.
Averaging them with cohort sizes gives one draw of the ATT. A single run therefore delivers both effects, each with a
posterior interval that carries the uncertainty about parallel trends. The interval for the ATT differs from the usual one, which assumes that
parallel trends holds exactly. The interval for the credible ATT also includes the uncertainty about the weights.

We build on three ideas. The first is to weight by how credible each comparison is. \citet{acemoglu2016} average synthetic control
estimates across firms and give more weight to firms that are matched better before the event. We carry this principle to cohorts and
to violations of parallel trends. The second is to separate what is shared from what is specific to a unit, which is common in models of outcome paths \citep{pang2022,gevorgyan2026}. We apply this split to departures from parallel trends, where it matters because violations
specific to a cohort tend to offset each other in an average, while a shared violation does not. The third is to share information about bias, which has proved useful when each estimate comes with a noisy measure of its own bias \citep{gelman2021,ling2026}. In
difference-in-differences the violation after treatment is never observed. What pre-trends reveal is how large violations
tend to be, and this is what our model shares across cohorts. Sharing matters most for the ATT. Its weights are fixed by
cohort sizes, so the uncertainty about a cohort with few pre-treatment changes enters in full. The credible ATT needs it less, because its weights
already fall when violations may be large. Sharing still keeps a cohort from earning a large weight only because its few pre-treatment changes happen to be small.

The method is easy to add to an existing study, because it needs only the event-study estimates of each cohort, their covariance matrix
and the cohort sizes. The credible ATT and
the ATT are most useful side by side. If they agree, the conclusion does not depend on how much weight the less credible cohorts receive. If they
differ, the weights show which cohorts are responsible.

We study the method in simulations with eight cohorts of different sizes that have between two and nine pre-treatment
changes. When cohorts differ in credibility, intervals for the credible ATT are 6 to 48\% shorter than those for the ATT and
cover the true value 97 to 99\% of the time. The largest gains arise when the cohorts with large violations are also those
with the fewest pre-treatment changes. When all cohorts have violations of similar size, the two intervals have nearly the same width and
coverage. When parallel trends holds exactly and effects differ across cohorts, the interval for the
credible ATT is 4 to 12\% wider, because a few pre-treatment years cannot confirm that all cohorts are equally credible.

Like other methods that learn from pre-trends, ours relies on violations staying similar in size after treatment. This matters more
for the credible ATT, because pre-trends also set its weights, and its coverage falls further than that of the ATT when large violations move to
other cohorts after treatment. We therefore report how much larger
violations would have to be before the conclusion changes, together with worst-case bounds.

We apply the method to fracking and county population in the United States, using the design of \citet{bartik2019}. The usual
estimate says that population was 1.1\% higher on average over the first three years. Our estimate of the ATT is 0.7\%, with an interval
from 0.3 to 1.1\%. The credible ATT is 0.3\%, with an interval from $-0.1$ to 0.8\%. The interval for the credible ATT is
not shorter here. What the credible ATT adds is a clear view of where the evidence comes from. The cohort with the calmest
pre-trends shows no gain, while the cohort with the largest gain had been growing much faster than its comparison counties for two
decades. The first carries 62\% of the weight in the credible ATT, compared with 32\% in the ATT. The evidence for a clear
rise in population therefore rests mainly on the cohorts that are hardest to defend.

Section~\ref{sec:setup} defines the credible ATT. Section~\ref{sec:model} presents the model, and Section~\ref{sec:works} explains
the choice of weights, what they can and cannot do, and what the interval guarantees. Section~\ref{sec:sim} reports the simulations and
Section~\ref{sec:app-frack} the application. Section~\ref{sec:conclusion} concludes.

\section{Setup}
\label{sec:setup}

This section defines the cohorts, the ATT and the violations of parallel trends. It then uses the violations to define the
credible ATT, and shows what pre-trends can and cannot tell us.

\subsection{Cohorts and the ATT}

We observe units over periods $t=1,\dots,T$. Some units adopt a treatment and keep it from then on. A cohort is the group
of units first treated in the same period, and we label it by that period, $g$. There are $G$ cohorts, and a further group
of units is never treated. Let $Y_{it}(0)$ be the outcome of unit $i$ in period $t$ without treatment, and let $Y_{it}(g)$
be its outcome when it is first treated in period $g$. Units do not respond before they are treated, so the two are equal
in every period before $g$.

We follow each cohort for its first $H+1$ treated periods, indexed by $h=0,\dots,H$. The effect for cohort $g$ after $h$
periods is
\begin{equation}
\tau_{gh} = E\left[\,Y_{i,g+h}(g)-Y_{i,g+h}(0) \mid \text{cohort } g\,\right],
\end{equation}
and the ATT is its average over cohorts,
\begin{equation}
\text{ATT}_h=\sum_{g}\omega_g\,\tau_{gh} ,
\end{equation}
where the weights $\omega_g$ are known, positive and sum to one. We set them proportional to the number of units in each cohort, so
that $\text{ATT}_h$ is the effect for the average treated unit. We also report the average of $\text{ATT}_h$ over the
$H+1$ periods. Every cohort is observed for all of them, so the same cohorts enter each average.

\subsection{Violations}

We measure violations one period at a time. The violation for cohort $g$ in period $t$ is the difference between the
change its outcome would have shown without treatment and the change in the never-treated group,
\begin{equation}
\delta_{gt}=E\left[\,Y_{it}(0)-Y_{i,t-1}(0)\mid \text{cohort } g\,\right]
-E\left[\,Y_{it}(0)-Y_{i,t-1}(0)\mid \text{never treated}\,\right].
\label{eq:delta}
\end{equation}
Parallel trends holds for cohort $g$ when $\delta_{gt}=0$ in every period. We allow $\delta_{gt}$ to differ from zero and
to differ across cohorts.

For each cohort we compare its change in outcomes with the change in the never-treated group, one period at a time. Before
treatment this comparison estimates the violation itself,
\begin{equation}
x_{gt}=\delta_{gt}+\varepsilon_{gt},\qquad t=2,\dots,g-1,
\label{eq:pre}
\end{equation}
where $\varepsilon_{gt}$ is sampling error. After treatment we compare the change since the last untreated period, $g-1$.
This comparison estimates the effect together with every violation that has occurred since then,
\begin{equation}
y_{gh}=\tau_{gh}+\sum_{k=0}^{h}\delta_{g,g+k}+u_{gh},
\label{eq:post}
\end{equation}
where $u_{gh}$ is sampling error. Violations add up, so effects further from treatment are harder to learn. The sampling
errors are correlated across periods and across cohorts because the estimates share data, including the same never-treated
group. We take their covariance matrix as given, as is common once the estimates have been computed.

These are the group-time estimates of \citet{callaway2021} with never-treated units as the comparison group. The base is
the previous period before treatment and period $g-1$ after it. We call $x_{gt}$ a pre-treatment change. In an event-study plot that uses a fixed base
period, it is the step from one lead to the next.

\subsection{The credible ATT}

Cohorts differ in how far they tend to depart from parallel trends. We treat the violations of a cohort as random draws
centered at zero and measure its credibility by their variance,
\begin{equation}
q_g^2=E\left[\delta_{gt}^2\right].
\label{eq:q}
\end{equation}
The expectation is over the process that generates violations from year to year, and we assume that this process is stable. The number $q_g$ is the typical size of a yearly violation in cohort $g$. A cohort is more credible when $q_g$ is smaller. The
variance is the same before and after treatment, which is the main assumption of the paper.

The credible ATT weights each cohort by its size divided by this variance,
\begin{equation}
\text{ATT}^{c}_h=\sum_g v_g\,\tau_{gh},\qquad v_g=\frac{\omega_g/q_g^2}{\sum_j\omega_j/q_j^2}.
\label{eq:catt}
\end{equation}
The weights are positive and sum to one, so the credible ATT is an average of the same cohort effects as the ATT. They do not
change with $h$. Suppose that there are three cohorts, treated in 2003, 2006 and 2010, that have
the same size and that violations in the 2003 cohort are twice as large as in the other two. The ATT gives each cohort one
third of the weight. The credible ATT gives 11\% to the 2003 cohort and 44\% to each of the others. No cohort is dropped. These statements
take every $q_g$ to be positive. If parallel trends holds exactly for all cohorts, they are equally credible and we set $v_g=\omega_g$.

The true weights are those that use the true $q_g$. The violation in a given year is a fact about the population, and data on
every unit would reveal it in each year before treatment. The number $q_g$ describes the process that produces these
violations, and we observe only a few years of it. With many units the violations before treatment become known, but $q_g$ and the weights remain
uncertain. They become known only as the number of pre-treatment years grows, provided that the process is stable and that
violations far apart in time are nearly unrelated. Proposition 3 in Section~\ref{sec:works} makes this precise. Even then the credible ATT is not known exactly, because the violations
after treatment are never observed. The same is true of the ATT. When parallel trends holds exactly, the data cannot confirm that all cohorts are
equally credible, so the weights remain uncertain however many units there are.

The credible ATT answers a different question from the ATT. The ATT is the effect for the average treated unit. The credible ATT
is the average effect in a population that leans towards cohorts whose trends are easier to defend. Let $r_g=v_g/\omega_g$
be the weight on each treated unit in cohort $g$ relative to its weight in the ATT. The average of $r_g$ over treated
units is one, and so
\begin{equation}
\text{ATT}^{c}_h-\text{ATT}_h=\sum_g\omega_g\,(r_g-1)\,(\tau_{gh}-\text{ATT}_h).
\label{eq:gap}
\end{equation}
This is the covariance between weights and effects across treated units. The two effects are equal when all cohorts are
equally credible, when all cohorts have the same effect, or more generally when effects are unrelated to credibility. They
differ when, for example, the cohorts with troubling pre-trends are also those that gain most. We therefore recommend
reporting the two effects together with the weights.

The weights depend on violations and leave out sampling error. A small cohort that is measured poorly is not treated as less
credible for that reason. Section~\ref{sec:works} explains why we choose this form for the weights.

Parallel trends is an assumption about a particular outcome, so a cohort can be credible for one outcome and less so for
another. The weights can therefore differ across outcomes in the same study. When several outcomes are studied, we recommend
reporting the weights for each. If effects are to be compared across outcomes, the weights of the main outcome can be used
for all of them.

\subsection{Pre-trends}

Equation \eqref{eq:post} shows the difficulty. The data reveal the sum of the effect and the violations but never the two
separately. The usual estimate, $\sum_g\omega_g\,y_{gh}$, is therefore off by the weighted average of the accumulated
violations even when sampling error is negligible. The usual interval around it reflects sampling error only. The error from violations is small when violations in different cohorts tend to offset
each other. It is not small when they push in the same direction or when one cohort carries most of the weight.

Pre-treatment changes do not reveal the violations after treatment. They reveal earlier violations for the same cohort, and so they are
informative about how large its violations tend to be. This is what both the weights in \eqref{eq:catt} and the uncertainty about the
effects depend on. How much they say depends on when the cohort is treated. A cohort
first treated in period $g$ has $g-2$ pre-treatment changes. Table~\ref{tab:example} returns to the panel that starts in
2000. The 2003 cohort has two changes, and the 2010 cohort has nine.

\begin{table}[ht]
\centering
\caption{Pre-treatment changes in a panel that starts in 2000}
\label{tab:example}
\begin{tabular}{lccc}
\toprule
Cohort & Years of the changes & Number of changes & Earliest change \\
\midrule
2003 & 2001 to 2002 & 2 & 2 years before treatment \\
2006 & 2001 to 2005 & 5 & 5 years before treatment \\
2010 & 2001 to 2009 & 9 & 9 years before treatment \\
\bottomrule
\end{tabular}
\end{table}

The table also shows why averaging the pre-trends over cohorts can mislead. Two years before treatment, the average
includes all three cohorts. Nine years before treatment, it includes only the 2010 cohort. If the 2003 cohort is the one
with large violations, most of the averaged pre-trend says nothing about it, although its effect still enters the ATT.
Keeping only the years that all cohorts share avoids this problem but leaves two changes and discards the rest.

Working cohort by cohort keeps every change and ties it to the cohort it describes. The cost is that an early cohort has
very few changes of its own. The model in the next section addresses this by letting cohorts learn from each other.

\section{Model}
\label{sec:model}

The model first says how violations arise and how much of them cohorts share. It then links the cohorts so that they learn
from each other, and sets priors for the few quantities that remain. We then show how the parts combine into one posterior
distribution for the credible ATT and the ATT.

\subsection{Shared and own violations}

We split the violation of cohort $g$ in period $t$ into two parts,
\begin{equation}
\delta_{gt}=c_{t-g}+\eta_{gt}.
\label{eq:split}
\end{equation}
The first part, $c_{t-g}$, is shared by all cohorts that are at the same time from treatment. It captures, for example, a
tendency of units to adopt when their outcomes have started to move. The second part, $\eta_{gt}$, belongs to cohort $g$
alone. Both are draws from normal distributions centered at zero,
\begin{equation}
c_{k}\sim N(0,\kappa^2),\qquad \eta_{gt}\sim N(0,\sigma_g^2),
\label{eq:viol}
\end{equation}
independently of each other, over time and across cohorts. The number $\kappa$ is the typical size of the shared part. The
number $\sigma_g$ is the typical size of cohort $g$'s own part, and it differs across cohorts. Parallel trends holds
exactly when $\kappa$ and every $\sigma_g$ are zero. The variance of a yearly violation is
\begin{equation}
q_g^2=\kappa^2+\sigma_g^2,
\label{eq:qmodel}
\end{equation}
so the weights of the credible ATT in \eqref{eq:catt} are proportional to $\omega_g/(\kappa^2+\sigma_g^2)$. The shared part enters the
violations of every cohort and brings their weights closer to the size shares.

Equation \eqref{eq:viol} holds in every period, before and after treatment. This is the assumption that carries the
method, because it is what lets pre-trends inform us about the years after treatment. It fails if treatment arrives
together with an unusual shock. Section~\ref{sec:works} shows what this costs.

Centering at zero means that we do not expect a violation in either direction. A cohort whose pre-treatment changes are
mostly positive is judged to have large violations, and the interval widens. Its trend is not carried forward. Section~\ref{sec:works} describes an extension that does so in part.

\subsection{Learning across cohorts}

The shared part is learned by comparing cohorts at the same distance from treatment. If their changes tend to have the same
sign, $\kappa$ is large. If they do not, $\kappa$ is small.

The own part is harder for an early cohort, which has too few changes to pin down $\sigma_g$ alone. Two small changes may simply be luck. We therefore let the
sizes come from a common distribution,
\begin{equation}
\sigma_g^2\mid s,\nu \sim \text{Inverse-Gamma}\left(\frac{\nu}{2},\,\frac{\nu s^2}{2}\right).
\label{eq:hier}
\end{equation}
Here $s$ is the typical size across cohorts, and $\nu$ measures how alike the cohorts are. When $\nu$ is small, the cohorts can
differ widely. When $\nu$ is large, every $\sigma_g$ is close to $s$. We also allow $\nu=\infty$, for which every $\sigma_g$ equals $s$. All cohorts are
then equally credible, and the credible ATT is the ATT.

The role of $\nu$ is easiest to see if the own violations before treatment were observed. Let $n_g=g-2$ be the number of
pre-treatment changes and $S_g=\sum_{t=2}^{g-1}\eta_{gt}^2$ the sum of the squared own violations. Given $s$ and $\nu$, the posterior of $\sigma_g^2$ is again inverse-gamma, and it is centered around
\begin{equation}
\frac{\nu\, s^2+S_g}{\nu+n_g}.
\label{eq:shrink}
\end{equation}
This is a weighted average of the common value $s^2$ and the cohort's own average squared violation. The common value
counts as much as $\nu$ extra changes would. With $\nu=4$, the 2003 cohort in Table~\ref{tab:example} has two changes and
puts a weight of one third on its own record. The 2010 cohort has nine and puts a weight of about 70\% on its own. We call this borrowing. Each
cohort borrows according to how little it knows. Because $s$ and $\nu$ are themselves learned from all cohorts, the data
also decide how much borrowing takes place.

Borrowing has a cost when a cohort with few changes differs from the rest. If its violations are larger than those of
other cohorts, it is pulled towards them, and its uncertainty is understated. If they are smaller, it looks less credible than it is. Section~\ref{sec:sim} compares the model with
a version that does not borrow.

Four quantities still need a prior. The priors on the effects and on the sizes of violations say little, and the prior
on $\nu$ treats equal and unequal credibility as equally likely. None of them depends on the units of the outcome.

\textit{Sizes $\kappa$ and $s$.} We use half-Cauchy priors. The scale is the median standard error of the pre-treatment
changes for $\kappa$ and twice that value for $s$. These priors allow violations close to zero as well as violations many
times larger than sampling error. Appendix~\ref{sec:prior} varies the scale and explains when a wider one is advisable.

\textit{Similarity $\nu$.} We give prior probability one half to $\nu=\infty$, the case in which all cohorts are equally credible. The other
half is split equally over the values 1, 2, 4, 8, 16, 32 and 64, which run from cohorts that share almost nothing to cohorts that are nearly
identical. The pre-trends then decide how far the weights move away from cohort sizes. When cohorts look alike, the weights stay close to their sizes. When
cohorts clearly differ, the probability of equal credibility falls towards zero. We report this probability, because it shows how strongly the data support a departure from the ATT.

\textit{Effects $\tau_{gh}$.} We use a flat prior for every effect, independently across cohorts and periods. The model
therefore does not assume that cohorts share an effect or that effects follow a pattern over time. It also means that the
estimates after treatment say nothing about the size of violations. All of that information comes from pre-trends.

\subsection{Posterior}

We now combine these parts. Stack the pre-treatment changes $x_{gt}$ in a vector $x$ and the estimates $y_{gh}$ in a
vector $y$. We treat their sampling errors as normal with a known covariance matrix, which has blocks $\Sigma_{xx}$, $\Sigma_{yx}$ and
$\Sigma_{yy}$. Let $w_h$ be the vector of weights for which $w_h'y=\sum_g\omega_g\,y_{gh}$. Let $\Omega$ be the covariance
matrix of the pre-treatment violations. Its diagonal entries are $\kappa^2+\sigma_g^2$, and its other entries are
$\kappa^2$ for two changes at the same distance from treatment and zero otherwise. Given $\kappa$ and the $\sigma_g$, the
posterior of $\text{ATT}_h$ is normal with mean and variance
\begin{align}
m_h &= w_h'y-w_h'\Sigma_{yx}(\Omega+\Sigma_{xx})^{-1}x, \label{eq:mean}\\
V_h &= \underbrace{w_h'\left[\Sigma_{yy}-\Sigma_{yx}(\Omega+\Sigma_{xx})^{-1}\Sigma_{yx}'\right]w_h}_{\text{sampling error}}
+\underbrace{(h+1)\Big(\kappa^2+\sum_{g}\omega_g^2\,\sigma_g^2\Big)}_{\text{violations of parallel trends}}. \label{eq:var}
\end{align}

The mean is the usual estimate with a correction for sampling error. Estimates before and after treatment share data, and
so a noisy pre-treatment change tells us something about the noise in the estimate after treatment. The correction is
small when violations are large relative to sampling error, because the pre-treatment changes then say little about noise.

The variance has two terms. The first is sampling error, and it is never larger than in the usual interval. The second is
the uncertainty about parallel trends. It grows with $h$ because violations add up. If parallel trends holds exactly, only
the first term is left.

Given the sizes, the weights $v_g$ are known as well. The posterior of $\text{ATT}^{c}_h$ is then given by the same formulas with $v_g$ in the place of
$\omega_g$.

The sizes are not known, so the posterior of each effect averages these normal distributions over the posterior of the
sizes. An interval that used a single best guess would ignore this step and would tend to be too narrow when pre-periods
are few. For the credible ATT the sizes matter twice. They determine how uncertain each cohort's effect is, and they
determine the weights. Its interval therefore also carries the uncertainty about the weights, which matters when effects
differ across cohorts. Averages over the treated periods are handled in the same way.

We draw from the posterior with a Gibbs sampler. Let $\eta$ be the vector of own violations before treatment, $c$ the vector of
shared violations before treatment, and $K$ the matrix of zeros and ones that links each pre-treatment change to its time from
treatment. The model for the pre-treatment changes is then $x=Kc+\eta+\varepsilon$. Let $D$ be the diagonal matrix with entry $\sigma_g^2$ for
each change of cohort $g$, and let $\Psi=\Sigma_{xx}+D$. Let $L$ be the number of elements of $c$, and let $\sigma$ stand for all the
$\sigma_g$. Each iteration has six steps. Every step uses the current values of the other quantities unless they are averaged out. Appendix~\ref{sec:sampler} gives the settings.

\textit{Step 1. Typical size and similarity.} With the $\sigma_g^2$ averaged out, the joint probability of $s$ and a finite $\nu$ is
\begin{equation}
p(s,\nu\mid\eta)\propto p(s)\,p(\nu)\prod_{g}\frac{\Gamma\left(\frac{\nu+n_g}{2}\right)}{\Gamma\left(\frac{\nu}{2}\right)}
\left(\frac{\nu s^2}{2}\right)^{\nu/2}\left(\frac{\nu s^2+S_g}{2}\right)^{-(\nu+n_g)/2}.
\label{eq:step1}
\end{equation}
For $\nu=\infty$ it is
\begin{equation}
p(s,\nu=\infty\mid\eta)\propto p(s)\,p(\nu=\infty)\prod_g s^{-n_g}\exp\left(-\frac{S_g}{2s^2}\right).
\label{eq:step1inf}
\end{equation}
Both leave out the same constant, so they can be compared directly. We evaluate them on a grid for $s$ and draw $s$ and $\nu$
together.

\textit{Step 2. Own sizes.} For finite $\nu$,
\begin{equation}
\sigma_g^2\mid s,\nu,\eta\sim\text{Inverse-Gamma}\left(\frac{\nu+n_g}{2},\,\frac{\nu s^2+S_g}{2}\right),
\end{equation}
independently across cohorts. For $\nu=\infty$ we set $\sigma_g=s$.

\textit{Step 3. Shared part.} With the own violations averaged out,
\begin{equation}
c\mid x,\kappa,\sigma\sim N\left(A^{-1}K'\Psi^{-1}x,\,A^{-1}\right),\qquad A=K'\Psi^{-1}K+\kappa^{-2}I .
\end{equation}
The size of the shared part is then drawn on a grid from
\begin{equation}
p(\kappa\mid c)\propto p(\kappa)\,\kappa^{-L}\exp\left(-\frac{c'c}{2\kappa^2}\right).
\end{equation}

\textit{Step 4. Own violations and sampling error.} The own violations are drawn from
\begin{equation}
\eta\mid x,c,\sigma\sim N\left(D\Psi^{-1}(x-Kc),\,D-D\Psi^{-1}D\right).
\label{eq:step4}
\end{equation}
What is left, $\varepsilon=x-Kc-\eta$, is sampling error. The sampling error after treatment is drawn from
\begin{equation}
u\mid\varepsilon\sim N\left(\Sigma_{yx}\Sigma_{xx}^{-1}\varepsilon,\,\Sigma_{yy}-\Sigma_{yx}\Sigma_{xx}^{-1}\Sigma_{yx}'\right).
\end{equation}

\textit{Step 5. Effects.} The violations after treatment are new draws, $c_k\sim N(0,\kappa^2)$ and $\eta_{g,g+k}\sim N(0,\sigma_g^2)$ for
$k=0,\dots,H$. The prior on the effects is flat, so each effect follows from \eqref{eq:post},
\begin{equation}
\tau_{gh}=y_{gh}-u_{gh}-\sum_{k=0}^{h}\left(c_k+\eta_{g,g+k}\right).
\end{equation}

\textit{Step 6. Credible ATT and ATT.} Compute the weights $v_g$ from the current $\kappa$ and $\sigma_g$. Average the $\tau_{gh}$ with these weights to
get one draw of $\text{ATT}^{c}_h$, and with the weights $\omega_g$ to get one draw of $\text{ATT}_h$.

Step 4 separates noise from violations. A small cohort may show large swings before treatment only because it is measured
poorly. The model compares those swings with their standard errors and does not count them as violations unless they are
larger than noise can explain.

The draws from step 6 form the posterior distributions of the credible ATT and the ATT. For each we report the median and the 95\% posterior
interval, which runs from the 2.5th to the 97.5th percentile. We call it the interval for short. We also report the average of each $v_g$ over the draws, which shows how much each
cohort counts. The method needs only the estimates $x$ and $y$, their covariance matrix and the cohort weights, so
it can be applied after estimation without returning to the unit-level data.

\section{Properties}
\label{sec:works}

This section answers four questions. Why do we divide by the variance of violations? Which part of the uncertainty can
weights reduce? What does the interval guarantee? What happens when violations change after treatment?

\subsection{Why these weights}

Many averages would give more weight to credible cohorts. We narrow them down with three requirements on $r_g$, the relative weight
on each treated unit in cohort $g$.
\begin{enumerate}
\item \textit{Only credibility matters.} The ratio $r_g/r_j$ depends only on $q_g$ and $q_j$.
\item \textit{More credible units never count less.} If $q_g\leq q_j$, then $r_g\geq r_j$.
\item \textit{Units of measurement do not matter.} Multiplying the outcome by a positive constant leaves the weights
unchanged.
\end{enumerate}
The first two imply that units in equally credible cohorts count equally, so the average is the ATT when all cohorts are equally
credible. They also imply that splitting a cohort into two parts with the same credibility changes nothing.

\medskip
\noindent\textbf{Proposition 1.} \textit{(i) For positive $q_g$, the three requirements hold if and only if $v_g$ is proportional to
$\omega_g\,q_g^{-p}$ for some $p\geq0$. (ii) Among all weights $r_g$ whose average over treated units is one, the choice $p=2$ is
the only one that minimizes}
\begin{equation}
\sum_g\omega_g\,r_g^2\,q_g^2 .
\label{eq:loss}
\end{equation}

\medskip
\noindent\textit{Proof.} (i) By the first requirement $r_g/r_j=F(q_g,q_j)$ for a function $F$ that satisfies
$F(a,b)F(b,c)=F(a,c)$. Hence $F(a,b)=f(a)/f(b)$ with $f(a)=F(a,1)$. The third requirement gives $F(ka,kb)=F(a,b)$ for every
$k>0$. Setting $b=1$ gives $f(ka)=f(k)f(a)$. By the second requirement $f$ does not increase. The only positive functions
with these two properties are $f(a)=a^{-p}$ with $p\geq0$. The converse is immediate. (ii) By the Cauchy--Schwarz
inequality,
\begin{equation}
1=\Big(\sum_g\omega_g r_g\Big)^2\leq\Big(\sum_g\omega_g r_g^2q_g^2\Big)\Big(\sum_g\omega_g/q_g^2\Big),
\end{equation}
with equality only when $r_g$ is proportional to $1/q_g^2$. \hfill$\square$

\medskip
The power $p$ sets how strongly the average responds to credibility. With $p=0$ it is the ATT. As $p$ grows, all weight moves to
the most credible cohort. Our choice of $p=2$ lies between the two. The quantity in \eqref{eq:loss} is the average over treated units of the squared
violation that each unit brings into the estimate. A unit brings in more when its cohort has larger violations and when it receives more weight.
Dividing by the variance makes this average as small as possible. It is also the familiar rule of weighting each unit
by its precision, with violations in the place of sampling error. Other criteria would lead to other weights, so $p=2$ is
a choice that we state openly.

\subsection{What weights can reduce}

The violations add an error to any average of cohort effects. Let $a_g$ be weights that sum to one, such as $\omega_g$ for the
ATT or $v_g$ for the credible ATT. From \eqref{eq:post}, the error is
\begin{equation}
B_h(a)=\sum_g a_g\sum_{k=0}^{h}\delta_{g,g+k}.
\end{equation}
\noindent\textbf{Proposition 2.} \textit{Under \eqref{eq:split} and \eqref{eq:viol}, for given weights $a_g$,}
\begin{equation}
\text{Var}\big(B_h(a)\big)=(h+1)\Big(\kappa^2+\sum_g a_g^2\sigma_g^2\Big).
\label{eq:prop1}
\end{equation}
\textit{If all cohorts have the same size, this variance is never larger for the credible ATT than for the ATT, and it is
strictly smaller unless all $\sigma_g$ are equal.}

\medskip
\noindent\textit{Proof.} The weights sum to one, so $B_h(a)=\sum_{k=0}^{h}\big(c_k+\sum_g a_g\eta_{g,g+k}\big)$. All terms
are independent. Each $c_k$ has variance $\kappa^2$, and each weighted sum of own violations has variance
$\sum_g a_g^2\sigma_g^2$. Adding over the $h+1$ values of $k$ gives \eqref{eq:prop1}. For the second part, let $\omega_g=1/G$. The
weights $v_g$ are then proportional to $1/(\kappa^2+\sigma_g^2)$, and they are the only weights that minimize $\sum_g a_g^2(\sigma_g^2+\kappa^2)$ among
those that sum to one. Hence
$\sum_g v_g^2\sigma_g^2+\kappa^2\sum_g v_g^2\leq\sum_g\omega_g^2\sigma_g^2+\kappa^2\sum_g\omega_g^2$, and the inequality is strict
unless $v_g=\omega_g$ for all $g$. Equal weights minimize the sum of squares, so $\sum_g v_g^2\geq\sum_g\omega_g^2$, and the result follows.
\hfill$\square$

\medskip
The proposition separates what weights can do from what they cannot. Own violations offset each other in an average, and
giving less weight to cohorts with large violations reduces their contribution further. The shared part, $\kappa^2$, is the
same for all weights. If most of the uncertainty comes from a shared drift, the credible ATT has little to offer over
the ATT.

When cohorts differ in size, the credible ATT usually has the smaller variance, but this is not guaranteed. If the largest
cohort is also the most credible, moving more weight to it leaves fewer cohorts to offset each other. Suppose that there is
no shared part and that two cohorts have size shares of 0.9 and 0.1 and variances of 1 and 10. The credible ATT puts 99\% of the weight on the
first cohort. Its variance per period is 0.98, compared with 0.91 for the ATT. The weights are chosen to represent treated units in proportion to their
credibility and do not aim for the shortest interval.

\subsection{What the interval guarantees}

The next result says when the interval is reliable and what makes it more informative. It takes the priors on the sizes of violations as given and
the sampling errors as normal with a known, positive definite covariance matrix.

\medskip
\noindent\textbf{Proposition 3.} \textit{Suppose that $G\geq2$ and that violations follow \eqref{eq:split} and \eqref{eq:viol} before and after treatment.}

\noindent\textit{(i) Average over sizes of violations drawn from their priors. The 95\% interval for $\text{ATT}_h$ covers the truth with probability 95\%, whatever the
effects are. The same holds for $\text{ATT}^{c}_h$ when the effects are drawn uniformly from $[-M,M]$ and $M$ grows without bound.}

\noindent\textit{(ii) Fix the sizes and the effects, and let the panel start earlier and earlier, so that every $n_g$ grows without bound. Suppose that
the eigenvalues of $\Sigma_{xx}$ stay bounded. For all sizes outside a set of prior probability zero, the posterior mean of each weight
converges to the true $v_g$ with probability one, and the coverage of both intervals converges to 95\%.}

\noindent\textit{(iii) Average over sizes as in (i) and fix the number of pre-treatment changes. However small sampling error is, the expected posterior variance of each weight stays above a positive
number that does not depend on it. The probability that either interval is shorter than $\ell$ is at most $\beta(\ell)$, where the function $\beta$ does not depend on sampling
error or on the effects and tends to zero with $\ell$.}

\medskip
Appendix~\ref{sec:proof} gives the proof. Part (i) says that the interval is right on average when the model is right. For the ATT this holds for every
value of the effects. For the credible ATT it also averages over the effects, because the weights are uncertain and an error in the weights matters more when effects differ. In
2,000 datasets drawn from the model, its coverage is between 94 and 95\% both when effects are zero and when they vary widely. Part (ii) shows that the priors stop mattering once
pre-trends are long. The weights are learned slowly, however. In an example with four cohorts, the average share of
the weight on the wrong cohorts is 37\% with three pre-treatment changes, 18\% with thirty and 13\% with sixty.

Part (iii) separates two kinds of information. More units reduce sampling error, but they do not show how a cohort behaves in years that we do not
observe. Credibility is learned from years of pre-trends, and a large sample does not replace them. Intervals can therefore
stay wide in very large datasets. This applies to the ATT as well, and the usual interval, which shrinks to a point, misses it. The result holds the priors fixed, while our default scales shrink with the standard errors (Appendix~\ref{sec:prior}).

\subsection{Changing violations}

The method learns the size of violations from the years before treatment. Suppose that violations after treatment are
$\lambda$ times as large. The variance in \eqref{eq:prop1} is then multiplied by $\lambda^2$. If violations are normal, their
sizes before treatment are known and sampling error is negligible, a 95\% interval covers the truth with probability
$2\Phi(1.96/\lambda)-1$, where $\Phi$ is the standard normal distribution function. This is 88\% for $\lambda=1.25$, 81\% for
$\lambda=1.5$ and 67\% for $\lambda=2$. Coverage of 90\% allows violations to grow by about 20\%. In practice the loss is
smaller because the sizes are not known and the interval already allows for that. In our simulations coverage is about 80\% when violations
double. This holds for the credible ATT as well. If all violations grow by the same factor, the weights in \eqref{eq:catt} do not
change.

The credible ATT faces a further risk when the violations of some cohorts grow and those of others shrink, because its weights
then favor the wrong cohorts. Suppose that there is no shared part and that two cohorts of equal size have violations of size 1 and 3. The credible
ATT puts 90\% of the weight on the first. Its variance per period is 0.9, compared with 2.5 for the ATT. If the
two sizes are swapped after treatment, the variance for the credible ATT becomes 7.3, while that for the ATT is still
2.5. An interval based on the earlier sizes would cover the truth 51\% of the time for the credible ATT and 95\% for the ATT.
What the credible ATT gains from informative pre-trends it can lose when they mislead.

This weakness is common to methods that learn from pre-trends. Pre-trends cannot reveal it, because a change in the size of
violations at the date of treatment leaves no trace before it.

The method therefore requires violations to stay similar in size, and this cannot be tested. We suggest showing how far the
requirement can fail before the conclusion changes. This is simple in our setting. Multiply the draws of the violations after treatment by a factor $\lambda$ and recompute the interval.
For the credible ATT the weights stay as they are. The smallest $\lambda$ at which the interval includes zero is a breakdown value, in the spirit of \citet{rambachan2023}. It
tells the reader how much larger violations would have to be after treatment than before it. We recommend reporting this
value with the interval, along with the posterior of $\kappa$ and of each $\sigma_g$, which shows whether the uncertainty
comes from a shared drift or from particular cohorts. Worst-case bounds are a useful complement because they do not rely on
violations being drawn from the same distribution before and after treatment.

The model also treats violations as independent over time. A drift that keeps the same direction for many years accumulates
faster than the model expects, so coverage can fall at longer horizons. The model can be extended to allow for this.
Let a share $\rho$ of the variance of each cohort's own violations come from a drift that is the same in every year,
\begin{equation}
\eta_{gt}=b_g+e_{gt},\qquad b_g\sim N(0,\rho\,\sigma_g^2),\qquad e_{gt}\sim N\big(0,(1-\rho)\,\sigma_g^2\big).
\label{eq:steady}
\end{equation}
The variance of a yearly violation is still $\kappa^2+\sigma_g^2$, so the credible ATT and its weights are defined as before, and
$\rho=0$ gives the main model. The share is learned from the pre-trends of all cohorts. When it is large, a cohort's average
drift before treatment is partly carried forward, and the variance of the accumulated own violations grows faster than the number of treated years. We use this
extension as a check on the application, and Appendix~\ref{sec:steady} gives the details. A steady drift that all cohorts share is not modeled separately, but the extension
captures much of it because it appears in every cohort.

One more case deserves care. The shared part
is tied to the time from treatment. A shock that belongs to a calendar year reaches cohorts at different times from
treatment, and the model captures it only in part. Cohorts reach their first treated period in different years, so such
shocks matter only when effects are followed for several periods.

\section{Simulations}
\label{sec:sim}

The simulations ask four questions. How much shorter are intervals for the credible ATT than those for the ATT? Are they
reliable? What happens when pre-trends mislead? How much does each part of
the model matter?

\subsection{Design}

There are eight cohorts and a never-treated group. The earliest cohort has two pre-treatment changes and the latest has
nine. Each cohort is followed for three treated periods, and effects are averaged over them. Cohort sizes are eight values
from 1 to 16, evenly spaced in logs and assigned in random order. A cohort of average size has sampling noise of 0.5 or
0.25 in each period, against violations that are typically around 1. Smaller cohorts are noisier.

Table~\ref{tab:designs} lists the nine designs. They form three groups. In the first, cohorts differ in credibility, which is the case the
credible ATT is meant for. In the second, cohorts are equally credible, so there is nothing to gain from
reweighting. In the third, pre-trends mislead, because violations after treatment do not resemble those before it.

\begin{table}[ht]
\centering
\caption{Simulation designs}
\label{tab:designs}
\small
\begin{tabular}{@{}>{\raggedright\arraybackslash}p{.23\textwidth}>{\raggedright\arraybackslash}p{.40\textwidth}>{\raggedright\arraybackslash}p{.29\textwidth}@{}}
\toprule
Design & Size of yearly violations & Purpose\\
\midrule
\multicolumn{3}{@{}l}{\textit{Cohorts differ in credibility}}\\
\addlinespace[2pt]
Random mix & Each cohort draws one of six types & A researcher rarely knows which type applies\\
\addlinespace[2pt]
Early cohorts worse & 3 in the three earliest cohorts, 0.5 in the others & Least credible cohorts have the fewest pre-treatment changes\\
\addlinespace[2pt]
Uneven & 2 in three random cohorts, 0.5 in the others & Credibility is unrelated to timing\\
\midrule
\multicolumn{3}{@{}l}{\textit{Cohorts are equally credible}}\\
\addlinespace[2pt]
Alike & 1 in every cohort & Own violations only\\
\addlinespace[2pt]
Common drift, changing & Own part 0.8, shared part 0.55 that changes with time from treatment & Violations that weights cannot remove\\
\addlinespace[2pt]
Common drift, steady & Own part 0.8, shared part 0.55 that is the same in every period & A shared drift that builds up faster than the model expects\\
\addlinespace[2pt]
Parallel trends holds & None & The cost of allowing for violations\\
\midrule
\multicolumn{3}{@{}l}{\textit{Pre-trends mislead}}\\
\addlinespace[2pt]
Violations double & 1 before treatment, 2 after it & All cohorts become less credible\\
\addlinespace[2pt]
Violations move & As in the uneven design before treatment. After it, the large violations belong to three other cohorts & Weights favor the wrong cohorts\\
\bottomrule
\end{tabular}
\end{table}

In the random mix a cohort satisfies parallel trends with probability 35\%, has independent violations of random size (25\%),
follows a steady trend (20\%), shifts temporarily in level (10\%), has large violations (5\%) or is hit by a shock only on
treatment (5\%). In half of the datasets a shock shared within calendar years is added.

We compare four intervals. Two come from our model, one for the credible ATT and one for the ATT. The weights of the credible ATT are recomputed for every draw from the posterior, as in Section~\ref{sec:model}. The other two follow a common practice. They drop every cohort whose own pre-trend is rejected at the 5\% level
and average the remaining cohorts by size. If every cohort is rejected, all are kept. One uses the usual interval, which assumes parallel trends for the cohorts that
are kept, and the other uses the interval from our model.

Each interval is judged against its own target. For the credible ATT, the target uses the true sizes of violations. True
effects are zero in the main results, so all four targets are zero and the intervals can be compared directly. This does
not test mistakes in the weights, because any weighted average of zero effects is zero. We therefore repeat six designs with
effects that differ across cohorts.

We settled on the weights in \eqref{eq:catt} and on the prior for $\nu$ after pilot runs on some of these designs. The results below come from new runs with new random seeds,
in which the methods and the designs were fixed beforehand. Unless stated otherwise, we use 2,000 datasets per case, so the
simulation error in coverage is about 0.5 percentage points.

\subsection{Results}

Table~\ref{tab:cred} shows coverage and width.

\begin{table}[ht]
\centering
\caption{Coverage and width of 95\% intervals}
\label{tab:cred}
\small\setlength{\tabcolsep}{3.4pt}
\begin{tabular}{llcccccccc}
\toprule
& & \multicolumn{4}{c}{Coverage (\%)} & \multicolumn{4}{c}{Median width}\\
\cmidrule(lr){3-6}\cmidrule(lr){7-10}
Design & Noise & \shortstack{Credible\\ATT} & ATT & \shortstack{Drop,\\usual} & \shortstack{Drop,\\model} & \shortstack{Credible\\ATT} & ATT & \shortstack{Drop,\\usual} & \shortstack{Drop,\\model}\\
\midrule
Random mix & 0.5 & 97.7 & 96.9 & 79.4 & 98.2 & 2.42 & 2.58 & 1.26 & 2.72\\
 & 0.25 & 96.7 & 94.9 & 72.1 & 96.0 & 1.70 & 2.15 & 0.75 & 2.04\\
Early cohorts worse & 0.5 & 98.0 & 94.5 & 75.9 & 94.5 & 2.77 & 4.21 & 1.62 & 3.19\\
 & 0.25 & 96.7 & 94.6 & 62.7 & 92.2 & 2.03 & 3.87 & 1.33 & 2.93\\
Uneven & 0.5 & 98.6 & 96.6 & 79.6 & 98.3 & 3.12 & 3.60 & 1.49 & 3.79\\
 & 0.25 & 97.8 & 96.4 & 66.4 & 96.8 & 2.23 & 3.10 & 1.16 & 3.30\\
\midrule
Alike & 0.5 & 98.5 & 98.4 & 67.3 & 96.2 & 3.13 & 3.15 & 1.89 & 4.25\\
 & 0.25 & 97.4 & 97.4 & 48.2 & 95.8 & 2.71 & 2.74 & 1.33 & 4.27\\
Common drift, changing & 0.5 & 95.5 & 95.6 & 62.7 & 95.4 & 3.64 & 3.66 & 1.82 & 4.52\\
 & 0.25 & 92.9 & 93.1 & 43.5 & 94.2 & 3.29 & 3.33 & 1.36 & 4.59\\
Common drift, steady & 0.5 & 95.4 & 95.5 & 50.1 & 93.9 & 3.52 & 3.54 & 1.87 & 4.47\\
 & 0.25 & 92.0 & 92.2 & 34.4 & 92.4 & 2.95 & 2.99 & 1.19 & 4.46\\
Parallel trends holds & 0.5 & 100.0 & 100.0 & 95.9 & 100.0 & 1.27 & 1.27 & 0.91 & 1.28\\
 & 0.25 & 100.0 & 100.0 & 94.9 & 100.0 & 0.64 & 0.64 & 0.45 & 0.64\\
\midrule
Violations double & 0.5 & 82.3 & 81.2 & 44.0 & 76.0 & 3.24 & 3.16 & 1.87 & 4.27\\
 & 0.25 & 78.8 & 77.4 & 26.2 & 72.3 & 2.82 & 2.74 & 1.33 & 4.22\\
Violations move & 0.5 & 92.6 & 95.0 & 51.1 & 85.9 & 3.23 & 3.57 & 1.46 & 3.78\\
 & 0.25 & 84.2 & 92.4 & 37.7 & 76.0 & 2.52 & 3.07 & 1.16 & 3.30\\
\bottomrule
\end{tabular}

\medskip
\begin{minipage}{.94\textwidth}\footnotesize Effects averaged over three treated periods, 2,000 datasets per row, true effects
equal to zero. ``Drop'' removes cohorts whose own pre-trend is rejected at the 5\% level and averages the rest by size, with
the usual interval or the interval from our model.\end{minipage}
\end{table}

\textit{When cohorts differ in credibility.} Intervals for the credible ATT are 6 to 48\% shorter than those for the ATT and cover the
truth 97 to 99\% of the time. The gain is larger when the data are precise, because the model can then tell cohorts apart
more easily. It is largest when the early cohorts are worse, at 34\% and 48\% for the two noise levels. This is a demanding case,
because the least credible cohorts have only two to four changes from which to learn. These cohorts hold about 38\% of the treated
units on average and receive 15\% and 9\% of the weight. The average posterior probability that all cohorts are equally credible, which starts
at one half, falls to 6\% and 1\% in this design and to 21\% and 5\% in the uneven design.

\textit{When cohorts are equally credible.} The two intervals nearly coincide. Their widths differ by at most 1.4\%, and
their coverage by at most 0.3 percentage points. The probability of equal credibility rises only slightly, to between 56 and 60\% on average, because a few
pre-treatment changes cannot show that cohorts are exactly alike. The estimated weights still stay close to the size shares. The lowest coverage
is 92.0\%, for a steady drift with precise data, where the ATT has 92.2\%. With a shared drift the credible ATT behaves like the ATT, because moving weight
across cohorts cannot remove a violation that all of them share. When parallel trends holds, both intervals are
about 40\% wider than the usual one, which is the cost of allowing for violations.

\textit{When pre-trends mislead.} When violations double after treatment, both intervals cover too little. Coverage is 79 to 82\% for the credible ATT and 77 to 81\% for the ATT. When large violations move to other cohorts, coverage falls
further for the credible ATT, to 92.6\% and 84.2\%, against 95.0\% and 92.4\% for the ATT. The credible ATT gives more weight to cohorts that look calm
before treatment, and here some of them have large violations afterwards. The breakdown value of Section~\ref{sec:works} shows how much a conclusion depends on this.

\textit{Dropping cohorts.} The usual interval after dropping cohorts covers the truth between 26 and 80\% of the time
whenever there are violations. Cohorts that pass the test can still have violations, and the usual interval ignores them.
Using our interval for the same cohorts restores most of the coverage when violations keep their size. These intervals are
13 to 58\% wider than those for the credible ATT across the designs with violations, because dropping cohorts leaves fewer over which own
violations can offset each other.

\textit{Effects that differ.} Appendix~\ref{sec:app} repeats six designs with effects that vary across cohorts, so that
mistakes in the weights matter. In the five designs with violations, coverage stays within one percentage point of
Table~\ref{tab:cred} or improves on it, and the gains are similar. When parallel trends holds, a few pre-treatment
changes cannot confirm that all cohorts are equally credible, and the remaining uncertainty about the weights makes intervals for the credible ATT 4\% and
12\% wider than those for the ATT. The difference grows with precision and reaches 50\% in an additional run with noise of 0.1. Coverage is close to 100\% in
all three cases.

\subsection{Checks}

Appendix~\ref{sec:app} examines the parts of the model for the credible ATT. The shared part protects against a common drift. Without it, coverage falls to
between 66 and 84\% when cohorts drift together. The cost is that intervals are longer when there is no common drift.

Learning across cohorts matters more for the ATT than for the credible ATT. It makes intervals for the ATT 8 to 35\% shorter in every design
in which violations keep their size. For the credible ATT, intervals are 3 to 21\% shorter when cohorts are equally credible,
but up to 11\% longer when cohorts differ. In an additional design in which only one cohort is calm, they are up to 21\% longer. The weights explain why the two effects respond differently. A cohort with few changes of its own may have very large
violations as far as its own record shows. In the ATT its weight is fixed, so this uncertainty enters in full, and learning
from other cohorts reduces it. In the credible ATT the weight is redrawn with the violations and falls whenever they are large, so
such a cohort adds little uncertainty in either case. Learning across cohorts also pulls their sizes together. When cohorts
differ, the calm cohorts, which carry most of the weight, then look less credible than they are. We keep this part of the model for three reasons. It shortens intervals for the
ATT, and it does the same for the credible ATT when cohorts are equally credible. It also keeps a cohort with few pre-treatment changes from earning a large
weight because those changes happened to be small.

When violations double, multiplying the violations after treatment by two, as suggested in Section~\ref{sec:works}, raises
the coverage of the credible ATT to about 98\% at both noise levels. This is more than 95\% because the model already allows for not knowing the sizes.
The appendix also reports coverage by period, other prior scales and an estimated covariance matrix. These change
little, except that coverage falls with the horizon under a steady common drift. The extension with steady drifts recovers much of this loss and costs little when there is no such drift. Finally, the appendix compares our interval for the ATT with
intervals based on averaged pre-trends, which can cover too little when the early cohorts are the ones with large violations.

\section{Application}
\label{sec:app-frack}

We apply the method to fracking and local population in the United States, using the design of \citet{bartik2019}. We ask
whether the conclusion depends on the cohorts whose parallel trends are hardest to defend.

\subsection{Setting and data}

Fracking made it profitable to extract oil and gas from shale. The change reached the shale plays of the United States
at different dates. \citet{bartik2019} date the year in which the potential for fracking in each play became public. They also rank the counties of each play by how productive the shale beneath
them is expected to be. Counties in the top quarter of their play are treated, and the other counties of the same play
form the comparison group. A cohort is the group of treated counties whose plays opened in the same year.

We take the treated counties and the dates from their replication data. The outcome is 100 times the log of county population from the
\citet{bea2025}, so effects are close to percent. The panel is annual and starts in 1990. We keep cohorts with at least four treated counties. This leaves eight
cohorts, first treated between 2001 and 2012, with 111 treated and 399 comparison counties. The cohorts have between 4 and
35 counties and between 10 and 21 pre-treatment changes. Each cohort is compared only with counties in its own plays, so the
never-treated group of Section~\ref{sec:setup} differs across cohorts. Nothing else in the method changes. We
study the average effect over the first three treated years and over the first five. The covariance matrix allows for
dependence over time within a county.

The same setting is studied by \citet{arora2026}, who keep only the cohorts whose pre-trends fall below a cutoff. Here
every cohort is kept, no cutoff is chosen, and each cohort counts in proportion to its credibility.

There are good reasons to doubt that parallel trends holds equally well in every cohort. The most productive counties of a play may already
have been on a different path when the play opened. The treated counties of the 2010 cohort, which include Denver and its suburbs, had been growing much
faster than the rest of their plays for two decades. In the 2008 cohort, 29 of the 35 treated counties lie in the
Marcellus play of the Appalachian region, where treated and comparison counties had followed almost the same path. The ATT weights both cohorts by their
size, while the credible ATT takes this difference into account.

\subsection{Results}

Table~\ref{tab:frack} reports the results. The breakdown value is the factor by which violations after treatment would
have to exceed those the model expects before our interval includes zero, called $\lambda$ in Section~\ref{sec:works}.

\begin{table}[ht]
\centering
\caption{Effect of fracking on county population}
\label{tab:frack}
\small\setlength{\tabcolsep}{3.5pt}
\begin{tabular}{lcccccc}
\toprule
& \multicolumn{3}{c}{First three years} & \multicolumn{3}{c}{First five years}\\
\cmidrule(lr){2-4}\cmidrule(lr){5-7}
& Estimate & 95\% interval & \shortstack{Break-\\down} & Estimate & 95\% interval & \shortstack{Break-\\down}\\
\midrule
ATT, usual & 1.11 & $[0.41,\,1.81]$ &  & 1.63 & $[0.87,\,2.38]$ & \\
ATT, our model & 0.69 & $[0.28,\,1.08]$ & 2.25 & 1.09 & $[0.59,\,1.59]$ & 3.00\\
Credible ATT & 0.30 & $[-0.09,\,0.79]$ & -- & 0.53 & $[0.03,\,1.15]$ & 1.25\\
\addlinespace
Difference & $-0.37$ & $[-0.77,\,0.02]$ &  & $-0.54$ & $[-1.06,\,-0.04]$ & \\
\bottomrule
\end{tabular}

\medskip
\begin{minipage}{.94\textwidth}\footnotesize Effects in log points, averaged over the first three or five treated years. The
estimates from our model are posterior medians. The last row is the credible ATT minus the ATT within each draw
from the posterior. The breakdown value is computed in steps of 0.25. A dash means that the interval already includes zero.\end{minipage}
\end{table}

\textit{The two effects.} The ATT says that fracking raised population. The usual estimate is 1.11 log points over three years, and our
interval for the ATT runs from 0.28 to 1.08. Violations would have to be 2.25 times as large as the model expects before this
interval includes zero. The credible ATT is less than half as large. Its median is 0.30, and its interval runs from
$-0.09$ to 0.79. A small gain in population remains likely, with a posterior probability of 93\%, but the interval no longer excludes
zero. This interval is slightly wider than the one for the ATT, so the difference in conclusions comes from the smaller estimate. Over five years the credible ATT is about half the ATT. Its interval excludes zero by a small margin, and the breakdown value is only 1.25.

The two effects share the same data and the same draws, so their difference is estimated more precisely than their separate
intervals suggest. Over five years the interval for the difference excludes zero. Over three years it just includes zero,
and the posterior probability that the credible ATT is the smaller of the two is 97\%.

\textit{Cohort weights.} The pre-trends show clearly that the cohorts are not equally credible. The posterior probability that they are is
practically zero, although it starts at one half. Table~\ref{tab:fweights} shows where the difference between the two effects comes from. In the 2008 cohort the
pre-treatment changes are typically 0.14 log points, the smallest of all cohorts. Its weight rises from 32\% in the ATT to
62\% in the credible ATT, and its population did not change relative to the comparison counties after treatment. In the 2010 cohort the pre-treatment changes are
typically 2.12 log points, about fifteen times as large. Its weight falls from 12\% to 2\%, and its estimated effect is the
largest. The cohorts of 2001 and 2003 together have a weight of 8\% in the ATT and almost none in the credible ATT.

\begin{table}[ht]
\centering
\caption{Cohorts and their weights}
\label{tab:fweights}
\small\setlength{\tabcolsep}{4.5pt}
\begin{tabular}{lccccccc}
\toprule
& & \multicolumn{2}{c}{Pre-treatment changes} & & & \multicolumn{2}{c}{Weight (\%)}\\
\cmidrule(lr){3-4}\cmidrule(lr){7-8}
Cohort & Counties & Number & Typical size & $\sigma_g$ & Estimate & ATT & Credible ATT\\
\midrule
2001 & 5 & 10 & 1.34 & 0.59 & 3.17 & 4.5 & 0.4 \, $[0,\,1]$\\
2003 & 4 & 12 & 1.58 & 1.29 & 1.29 & 3.6 & 0.1 \, $[0,\,0]$\\
2005 & 12 & 14 & 1.59 & 0.20 & 2.66 & 10.8 & 9.1 \, $[1,\,26]$\\
2007 & 12 & 16 & 0.35 & 0.26 & 1.84 & 10.8 & 5.1 \, $[1,\,14]$\\
2008 & 35 & 17 & 0.14 & 0.11 & $-0.06$ & 31.5 & 62.1 \, $[35,\,86]$\\
2009 & 21 & 18 & 0.39 & 0.18 & 0.57 & 18.9 & 18.0 \, $[4,\,42]$\\
2010 & 13 & 19 & 2.12 & 0.50 & 3.34 & 11.7 & 1.5 \, $[0,\,4]$\\
2012 & 9 & 21 & 0.51 & 0.26 & $-0.56$ & 8.1 & 3.7 \, $[1,\,9]$\\
\bottomrule
\end{tabular}

\medskip
\begin{minipage}{.94\textwidth}\footnotesize Results for the first three years, in log points. The typical size is the root
mean square of the yearly pre-treatment changes. $\sigma_g$ is the posterior median. The estimate is the usual one for each
cohort. Weights in the credible ATT are averages over the draws from the posterior, with 95\% intervals in brackets.\end{minipage}
\end{table}

The weights do not simply follow the size of the pre-treatment changes, because the model separates violations from sampling error. In the 2010 cohort it attributes
a large part of the changes to sampling error, so $\sigma_g$ is 0.50 and not 2.12. This is still more than four times its value in the 2008 cohort. The changes in the 2005 cohort are as large as those in the
2003 cohort, but the largest ones fall in years with large sampling error, so the model attributes most of them to noise and the cohort keeps most of its weight.
The weights are also uncertain. For the 2008 cohort the interval runs from 35 to 86\%, all of it above the weight in the ATT. The interval for the credible ATT
includes this uncertainty.

\textit{Why the ATT is larger.} The 2010 cohort has the largest estimated effect, and its pre-trends make this effect hard to defend. Before 2010 population in its treated counties grew about
2.0 log points a year faster than in the rest of their plays. Growth at that pace alone would give an average gap of 4.0 log points over
the first three years, more than the estimated 3.3. The cohort therefore gives little evidence that fracking raised population,
but it accounts for about a third of the usual estimate of the ATT. The four cohorts with the largest pre-treatment changes hold 31\% of the
treated counties and together account for almost four fifths of that estimate.

Most of the difference between the two effects comes from the weights. If we apply the average credible weights to the usual
cohort estimates, the three-year estimate falls from 1.11 to 0.45 log points. The model also lowers the ATT itself, from
1.11 to 0.69. This is the correction for sampling error in \eqref{eq:mean}. Within a cohort, counties that grew faster before treatment also tended to
grow faster after it, so sampling errors before and after treatment are correlated. When the model treats part of a cohort's fast growth before treatment as
sampling error, it expects some of the same error after treatment and removes it.

\textit{Whose effect.} The credible ATT mostly describes the 2008 cohort, which carries 62\% of the weight, and within it the counties of the Marcellus play.
A smaller effect there has two possible explanations. Fracking may have raised population less in these counties than elsewhere, in
which case the ATT and the credible ATT are both correct and answer different questions. Or the larger estimates of
other cohorts may partly reflect growth that would have happened anyway. The data cannot fully separate the two. They do
show that the evidence for a clear rise in population comes mainly from cohorts whose parallel trends are hardest to defend.

\subsection{Robustness}

\textit{Sample and data.} Table~\ref{tab:frob} repeats the three-year results with other choices. The panel can start earlier or later, the
population series can come from \citet{bartik2019}, and the standard errors can be clustered by state. The model can also
allow part of each cohort's violations to be a steady drift, as in \eqref{eq:steady}. In each of these five cases
the ATT excludes zero and the credible ATT includes it. The posterior median of the credible ATT lies between 0.14 and 0.32.

\begin{table}[ht]
\centering
\caption{Other choices, first three years}
\label{tab:frob}
\small\setlength{\tabcolsep}{7pt}
\begin{tabular}{lccc}
\toprule
& ATT & Credible ATT & Difference\\
\midrule
Main results & $[0.28,\,1.08]$ & $[-0.09,\,0.79]$ & $[-0.77,\,0.02]$\\
\addlinespace
Panel starts in 1985 & $[0.26,\,1.14]$ & $[-0.21,\,0.57]$ & $[-0.97,\,-0.15]$\\
Panel starts in 1995 & $[0.23,\,1.12]$ & $[-0.15,\,0.77]$ & $[-0.84,\,0.04]$\\
Population series of \citet{bartik2019} & $[0.35,\,1.15]$ & $[-0.09,\,0.82]$ & $[-0.84,\,0.00]$\\
Clustered by state & $[0.37,\,1.41]$ & $[-0.24,\,0.77]$ & $[-1.13,\,-0.22]$\\
Steady drifts allowed & $[0.22,\,1.00]$ & $[-0.09,\,0.79]$ & $[-0.69,\,0.10]$\\
\addlinespace
Without 2001 & $[0.29,\,1.08]$ & $[-0.09,\,0.78]$ & $[-0.78,\,0.02]$\\
Without 2003 & $[0.28,\,1.05]$ & $[-0.08,\,0.81]$ & $[-0.72,\,0.03]$\\
Without 2005 & $[0.28,\,1.12]$ & $[-0.14,\,0.79]$ & $[-0.84,\,0.02]$\\
Without 2007 & $[0.17,\,1.01]$ & $[-0.17,\,0.73]$ & $[-0.75,\,0.07]$\\
Without 2008 & $[0.43,\,1.59]$ & $[0.29,\,1.51]$ & $[-0.50,\,0.29]$\\
Without 2009 & $[0.15,\,1.05]$ & $[-0.24,\,0.61]$ & $[-0.85,\,-0.06]$\\
Without 2010 & $[0.13,\,0.92]$ & $[-0.12,\,0.75]$ & $[-0.64,\,0.14]$\\
Without 2012 & $[0.34,\,1.18]$ & $[-0.09,\,0.85]$ & $[-0.86,\,0.01]$\\
\bottomrule
\end{tabular}

\medskip
\begin{minipage}{.86\textwidth}\footnotesize 95\% intervals in log points. The population series of \citet{bartik2019} ends in
2014. Some cohorts lie in one or two states, so clustering by state is only a rough check.\end{minipage}
\end{table}

\textit{Steady drifts.} The 2010 cohort raises the question of what happens when a cohort drifts in the same direction for many
years. With steady drifts allowed, the posterior median of $\rho$ is 0.80, with an interval from 0.55 to 0.95, so drifts matter in these data. The effect for the
2010 cohort over three years falls from 1.87 to 0.12, because most of its growth after treatment continues its earlier growth. The ATT falls from
0.69 to 0.61, and its breakdown value falls from 2.25 to 1.50. Over five years it falls from 1.09 to 0.96, and the breakdown value from 3.00 to 1.75.
The credible ATT hardly moves. It is 0.30 over three years and 0.52 over five, because it already gives the
2010 cohort little weight. The smaller ATT also narrows the gap between the two effects, and the interval for the five-year difference then just includes zero.

\textit{One cohort at a time.} The conclusion does not depend on any single cohort with poor pre-trends. It does depend on the 2008 cohort. Without it
the credible ATT is 0.90, the ATT is 1.01, and both intervals exclude zero. This is what the method is meant to show. The
most credible cohort is the one that does not show a gain, and a reader who has reasons to set it aside will reach a different conclusion.
Appendix~\ref{sec:appB} reports the same checks over five years. The credible ATT remains about half the ATT or less unless the 2008 or the 2010 cohort is left
out, but its interval includes zero in seven of the thirteen checks. We therefore do not rely on the narrow margin in Table~\ref{tab:frack}.

\textit{Earlier dates.} As a further check, we move treatment three to eight years earlier and estimate the effect over the three years that follow, all
of which come before actual treatment. Our intervals for the ATT and the credible ATT include zero in all six tests,
while the usual interval excludes zero in one. Appendix~\ref{sec:appB} reports the results. Our intervals also include zero in all six tests when steady drifts are allowed.

\textit{Worst-case bounds.} Our intervals treat violations as random draws. The bounds of \citet{rambachan2023} instead allow any violation in a year after
treatment that is at most $\bar M$ times the largest one seen before it. We compute them for the usual estimate of the ATT from the ten pre-treatment
changes that all cohorts share. The interval includes zero from $\bar M=0.65$ over three years and from $\bar M=0.60$ over
five. The usual estimate therefore excludes zero as long as violations after treatment stay
below about 60\% of the largest one in the averaged pre-trends. At
$\bar M=1$ the interval runs from $-0.60$ to 3.34 over three years. Averaging also smooths over the differences between cohorts
that the credible ATT uses. The largest yearly change in the averaged pre-trends is 0.37 log points, while the average yearly change in the 2010 cohort alone is 2.0.

\textit{Other concerns.} The dates follow the spread of a technology, so they are unlikely to respond to population in a
single county. This does not rule out a shock that arrived with the opening of a play. Many plays opened around the
recession of 2008, although comparing counties within a play removes shocks common to the play. Workers may also have
moved from the comparison counties to the treated ones, which would make both effects too large, and reweighting cohorts
does not remove this. Finally, the smallest
cohorts have only four and five counties, so their standard errors are rough.

\section{Conclusion}
\label{sec:conclusion}

In staggered designs parallel trends is often easier to believe for some cohorts than for others. This paper proposes the
credible ATT, which weights each cohort by its size divided by the variance of its violations of parallel trends. It keeps every cohort, needs
no cutoff and equals the ATT when all cohorts are equally credible. A Bayesian model learns from the
pre-trends of all cohorts how large violations tend to be. It delivers the weights, the credible ATT and the ATT, each effect with an interval that carries the
uncertainty about parallel trends.

In our simulations intervals for the credible ATT are 6 to 48\% shorter than those for the ATT when cohorts differ in
credibility, and they remain reliable. When cohorts are equally credible the two nearly coincide, except that the interval for the credible ATT is
somewhat wider when parallel trends holds exactly and effects differ across cohorts. In the application, the ATT says that
fracking raised county population, while the credible ATT is less than half as large over the first three years and its
interval includes zero. The cohort with the calmest pre-trends shows no gain, and its weight rises from 32\% in the ATT to
62\% in the credible ATT.

Like other methods that learn from pre-trends, ours relies on violations staying similar in size after treatment. The credible ATT relies on
this more than the ATT does, because pre-trends also set its weights. Pre-trends cannot confirm that this holds, so knowledge of why cohorts adopted when they did
remains important. The breakdown value and worst-case bounds show how much a conclusion depends on it.

We recommend reporting the credible ATT beside the ATT, together with the cohort weights. The ATT describes the average treated unit, and the
credible ATT describes the effect where the evidence is most believable. If the two agree, the
conclusion does not depend on how the cohorts are weighted by credibility. If they differ, the weights show which cohorts are responsible, and
the reader can judge whether effects differ across cohorts or whether the estimates of the less credible cohorts reflect violations of
parallel trends. In either case the reader learns how much of the conclusion rests on evidence that is easy to defend.

\bibliographystyle{apalike}
\bibliography{refs}

\begin{thebibliography}{}

\bibitem[Acemoglu et~al., 2016]{acemoglu2016}
Acemoglu, D., Johnson, S., Kermani, A., Kwak, J., and Mitton, T. (2016).
\newblock The value of connections in turbulent times: Evidence from the
  {United States}.
\newblock {\em Journal of Financial Economics}, 121(2):368--391.

\bibitem[Arora and Chand, 2026]{arora2026}
Arora, P. and Chand, A. (2026).
\newblock Trading scope for credibility in difference-in-differences.
\newblock arXiv:2608.16867.

\bibitem[Bartik et~al., 2019]{bartik2019}
Bartik, A.~W., Currie, J., Greenstone, M., and Knittel, C.~R. (2019).
\newblock The local economic and welfare consequences of hydraulic fracturing.
\newblock {\em American Economic Journal: Applied Economics}, 11(4):105--155.

\bibitem[Callaway and Sant'Anna, 2021]{callaway2021}
Callaway, B. and Sant'Anna, P. H.~C. (2021).
\newblock Difference-in-differences with multiple time periods.
\newblock {\em Journal of Econometrics}, 225(2):200--230.

\bibitem[Gelman and V{\'a}k{\'a}r, 2021]{gelman2021}
Gelman, A. and V{\'a}k{\'a}r, M. (2021).
\newblock Slamming the sham: A {Bayesian} model for adaptive adjustment with
  noisy control data.
\newblock {\em Statistics in Medicine}, 40(15):3403--3424.

\bibitem[Gevorgyan et~al., 2026]{gevorgyan2026}
Gevorgyan, H., Kalogeropoulos, K., and Alexopoulos, A. (2026).
\newblock Exchangeable {Gaussian} processes for staggered-adoption policy
  evaluation.
\newblock arXiv:2602.21031.

\bibitem[Harmon et~al., 2026]{harmon2026}
Harmon, N.~A., Schenk, T., and S{\o}lvsten, M. (2026).
\newblock Approximately parallel trends.
\newblock arXiv:2612.15087.

\bibitem[Kwon and Roth, 2024]{kwonroth2024}
Kwon, S. and Roth, J. (2024).
\newblock {(Empirical) Bayes} approaches to parallel trends.
\newblock {\em AEA Papers and Proceedings}, 114:606--609.

\bibitem[Leavitt, 2021]{leavitt2021}
Leavitt, T. (2021).
\newblock {\em Design-based, {Bayesian} Causal Inference for the
  Social-Sciences}.
\newblock PhD thesis, Columbia University.

\bibitem[Ling et~al., 2026]{ling2026}
Ling, W., Li, S., Guan, J., and Ignatiadis, N. (2026).
\newblock Empirical {Bayes} rebiasing.
\newblock arXiv:2605.08069.

\bibitem[Liu, 2026]{liu2026}
Liu, Z. (2026).
\newblock Cohort-anchored {HonestDiD}.
\newblock arXiv:2509.01829.

\bibitem[Pang et~al., 2022]{pang2022}
Pang, X., Liu, L., and Xu, Y. (2022).
\newblock A {Bayesian} alternative to synthetic control for comparative case
  studies.
\newblock {\em Political Analysis}, 30(2):269--288.

\bibitem[Rambachan and Roth, 2023]{rambachan2023}
Rambachan, A. and Roth, J. (2023).
\newblock A more credible approach to parallel trends.
\newblock {\em Review of Economic Studies}, 90(5):2555--2591.

\bibitem[{U.S. Bureau of Economic Analysis}, 2026]{bea2025}
{U.S. Bureau of Economic Analysis} (2026).
\newblock Personal income by major component, by county ({CAINC4}).
\newblock Regional Economic Accounts, 1969--2025.

\end{thebibliography}

\newpage
\appendix
\section{Computation}
\label{sec:sampler}

This section gives the changes to the sampler of Section~\ref{sec:model} when steady drifts are allowed, and the settings we use.

\subsection{Steady drifts}

With the extension in \eqref{eq:steady}, the own violations of a cohort are correlated over time. In Steps 3 and 4 the block of $D$ for
cohort $g$ has $\sigma_g^2$ on the diagonal and $\rho\,\sigma_g^2$ elsewhere. In Steps 1 and 2 the sum $S_g$ is replaced by
\begin{equation}
Q_g(\rho)=\frac{1}{1-\rho}\left(S_g-\frac{\rho\,T_g^2}{1-\rho+\rho\,n_g}\right),\qquad T_g=\sum_{t=2}^{g-1}\eta_{gt}.
\end{equation}
After Step 2 the share is drawn from its grid of values with probability
\begin{equation}
p(\rho\mid\eta,\sigma)\propto\prod_g(1-\rho)^{-(n_g-1)/2}\,(1-\rho+\rho\,n_g)^{-1/2}\exp\left(-\frac{Q_g(\rho)}{2\sigma_g^2}\right).
\end{equation}
The drifts $b_g$ are averaged out in all of these steps. Before Step 5 they are drawn from
\begin{equation}
b_g\mid\eta,\sigma,\rho\sim N\left(\frac{\rho\,T_g}{1-\rho+\rho\,n_g},\,\frac{\rho(1-\rho)\,\sigma_g^2}{1-\rho+\rho\,n_g}\right),
\end{equation}
and the own violations after treatment are $b_g$ plus new draws from $N(0,(1-\rho)\sigma_g^2)$.

\subsection{Settings}

The grids for $s$ and $\kappa$ are evenly spaced in logs and expressed in units of the median standard error of the pre-treatment changes.
In the simulations they have 50 points between 0.007 and 33, and we use 1,000 iterations per dataset and discard the first 200. In the application they have 60
points between 0.007 and 148. The main results there and their version with steady drifts combine 40 chains of 3,000 iterations, and the other estimates combine 20 chains of
2,000. We discard the first 500 iterations of each chain.

\section{Additional Simulations}
\label{sec:app}

All tables refer to 95\% intervals. Unless stated otherwise, they use 2,000 datasets per case, true effects are zero, and
results are for the credible ATT averaged over the three treated periods. Coverage is in percent. Tables~\ref{tab:parts} and~\ref{tab:horizon} use the same
datasets as Table~\ref{tab:cred}. The other checks use separate datasets, so their numbers differ slightly. The score is the width of the interval plus a penalty of 40 times the distance by
which it misses the truth, averaged over datasets. Lower values are better. It prevents a method from looking good only because its intervals are too short.

\subsection{Parts of the model}

Table~\ref{tab:parts} compares the model with two versions that each remove one part. Without borrowing, each $\sigma_g$ is learned only from the cohort's own changes, and
equal credibility receives no special probability. Without the shared part, $\kappa$ is set to zero.

\begin{table}[ht]
\centering
\caption{Parts of the model, credible ATT}
\label{tab:parts}
\small\setlength{\tabcolsep}{2.1pt}
\begin{tabular}{llccccccccc}
\toprule
& & \multicolumn{3}{c}{Coverage (\%)} & \multicolumn{3}{c}{Median width} & \multicolumn{3}{c}{Score}\\
\cmidrule(lr){3-5}\cmidrule(lr){6-8}\cmidrule(lr){9-11}
Design & Noise & Full & \shortstack{No bor-\\rowing} & \shortstack{No\\shared} & Full & \shortstack{No bor-\\rowing} & \shortstack{No\\shared} & Full & \shortstack{No bor-\\rowing} & \shortstack{No\\shared}\\
\midrule
Random mix & 0.5 & 97.7 & 99.1 & 93.7 & 2.42 & 2.39 & 1.86 & 2.73 & 2.59 & 2.52\\
 & 0.25 & 96.7 & 98.4 & 93.4 & 1.70 & 1.53 & 1.38 & 2.04 & 1.77 & 1.95\\
Early cohorts worse & 0.5 & 98.0 & 99.5 & 95.9 & 2.77 & 2.77 & 2.32 & 3.08 & 2.96 & 2.80\\
 & 0.25 & 96.7 & 97.8 & 94.4 & 2.03 & 2.02 & 1.71 & 2.38 & 2.25 & 2.22\\
Uneven & 0.5 & 98.6 & 99.2 & 96.6 & 3.12 & 2.88 & 2.48 & 3.33 & 3.01 & 2.87\\
 & 0.25 & 97.8 & 98.1 & 95.5 & 2.23 & 2.07 & 1.86 & 2.43 & 2.23 & 2.19\\
\midrule
Alike & 0.5 & 98.5 & 99.1 & 94.9 & 3.13 & 3.45 & 2.49 & 3.26 & 3.58 & 2.95\\
 & 0.25 & 97.4 & 97.8 & 95.2 & 2.71 & 2.83 & 2.31 & 2.96 & 3.09 & 2.76\\
Common drift, changing & 0.5 & 95.5 & 95.8 & 83.7 & 3.64 & 3.75 & 2.39 & 4.44 & 4.46 & 4.98\\
 & 0.25 & 92.9 & 93.5 & 81.9 & 3.29 & 3.44 & 2.23 & 4.53 & 4.58 & 5.44\\
Common drift, steady & 0.5 & 95.4 & 95.7 & 68.5 & 3.52 & 3.70 & 2.43 & 4.35 & 4.56 & 8.19\\
 & 0.25 & 92.0 & 92.3 & 65.7 & 2.95 & 3.11 & 2.18 & 4.31 & 4.41 & 9.11\\
Parallel trends holds & 0.5 & 100.0 & 100.0 & 98.6 & 1.27 & 1.60 & 0.80 & 1.34 & 1.63 & 0.85\\
 & 0.25 & 100.0 & 100.0 & 98.6 & 0.64 & 0.80 & 0.40 & 0.67 & 0.81 & 0.43\\
\midrule
Violations double & 0.5 & 82.3 & 91.7 & 73.6 & 3.24 & 4.27 & 2.64 & 6.90 & 5.81 & 8.69\\
 & 0.25 & 78.8 & 87.9 & 71.6 & 2.82 & 3.58 & 2.44 & 7.51 & 6.36 & 8.90\\
Violations move & 0.5 & 92.6 & 92.8 & 88.2 & 3.23 & 3.42 & 2.70 & 4.59 & 4.87 & 4.89\\
 & 0.25 & 84.2 & 85.9 & 80.2 & 2.52 & 2.73 & 2.24 & 5.35 & 5.20 & 5.76\\
\bottomrule
\end{tabular}
\end{table}

\textit{Shared part.} Without it, coverage under a common drift falls to 82 to 84\% when the drift changes and to 66 to 69\% when it
is steady. The protection has a price. In the three designs in which cohorts differ, intervals without the shared part are 16 to 23\% shorter and
cover the truth 93 to 97\% of the time.

\textit{Borrowing.} When cohorts are equally credible, borrowing makes intervals 3 to 21\% shorter. In
the three designs of Table~\ref{tab:parts} in which cohorts differ, it does not help the credible ATT. Intervals are then up to 11\% longer than without borrowing and the score is higher, because
borrowing pulls the cohorts together and the weights respond less to their differences. The version without borrowing also
has higher coverage when violations double or move. For the ATT borrowing makes intervals 8 to 35\% shorter
in every design in which violations keep their size.

Two further designs, chosen after a pilot and then run with new seeds, show the main benefit and the main cost for the weights. Borrowing protects them when a short pre-trend is calm by chance. Suppose that the earliest cohort has violations of size 2 and
the others of size 1, but that its two pre-treatment changes happen to have a root mean square below 0.5. The true weight of this cohort is 4\%. Without borrowing it
receives 18 to 25\% on average. With borrowing it receives 13 to 14\%, which is its size share, and intervals are 11 to 14\% shorter. The cost is larger when a single cohort is
calm, because it then looks too much like the others. If one cohort has violations of size 0.5 and the others of size 2, borrowing makes intervals 6 to 21\% longer. Coverage is at least 94\% in both designs with either version.

\subsection{Coverage by period}

Table~\ref{tab:horizon} reports coverage for each treated period. Coverage is similar across periods in most designs. The
exception is a steady common drift. It accumulates faster than the model expects, and coverage falls from 97 to 98\% in the
first period to 90 to 94\% in the third.

\begin{table}[ht]
\centering
\caption{Coverage by treated period, credible ATT (\%)}
\label{tab:horizon}
\small
\begin{tabular}{llcccc}
\toprule
Design & Noise & First & Second & Third & Average\\
\midrule
Random mix & 0.5 & 97.9 & 98.2 & 97.7 & 97.7\\
 & 0.25 & 97.2 & 97.5 & 96.6 & 96.7\\
Early cohorts worse & 0.5 & 97.5 & 97.7 & 98.6 & 98.0\\
 & 0.25 & 97.2 & 96.7 & 96.6 & 96.7\\
Uneven & 0.5 & 98.3 & 98.1 & 98.8 & 98.6\\
 & 0.25 & 97.2 & 98.2 & 98.0 & 97.8\\
\midrule
Alike & 0.5 & 98.5 & 98.6 & 98.4 & 98.5\\
 & 0.25 & 97.7 & 97.4 & 97.6 & 97.4\\
Common drift, changing & 0.5 & 95.1 & 95.4 & 95.6 & 95.5\\
 & 0.25 & 93.7 & 93.1 & 92.7 & 92.9\\
Common drift, steady & 0.5 & 98.1 & 97.2 & 94.2 & 95.4\\
 & 0.25 & 97.3 & 94.9 & 90.2 & 92.0\\
Parallel trends holds & 0.5 & 99.3 & 99.8 & 100.0 & 100.0\\
 & 0.25 & 99.0 & 99.8 & 99.9 & 100.0\\
\midrule
Violations double & 0.5 & 84.2 & 83.5 & 82.7 & 82.3\\
 & 0.25 & 78.8 & 78.2 & 79.0 & 78.8\\
Violations move & 0.5 & 93.2 & 92.8 & 93.0 & 92.6\\
 & 0.25 & 86.2 & 84.4 & 84.0 & 84.2\\
\bottomrule
\end{tabular}
\end{table}

\subsection{Prior scale}
\label{sec:prior}

The default scales of the priors on $\kappa$ and $s$ are one and two median standard errors of the pre-treatment changes.
Table~\ref{tab:prior} multiplies both by one half, two and four, and every row for a design uses the same datasets. Coverage is never below 95.9\%.
Wider priors give slightly wider intervals, and the median width changes by at most 8\%.

\begin{table}[ht]
\centering
\caption{Prior scale, credible ATT}
\label{tab:prior}
\small
\begin{tabular}{llcccccc}
\toprule
& & \multicolumn{3}{c}{Noise 0.5} & \multicolumn{3}{c}{Noise 0.25}\\
\cmidrule(lr){3-5}\cmidrule(lr){6-8}
Design & Scale & Coverage & Width & Score & Coverage & Width & Score\\
\midrule
Random mix & Half & 97.6 & 2.26 & 2.55 & 96.7 & 1.57 & 1.93\\
 & Default & 97.9 & 2.41 & 2.67 & 97.2 & 1.71 & 2.00\\
 & Twice & 98.2 & 2.49 & 2.76 & 97.7 & 1.80 & 2.06\\
 & Four times & 98.2 & 2.54 & 2.81 & 97.6 & 1.84 & 2.11\\
Early cohorts worse & Half & 97.6 & 2.60 & 2.92 & 95.9 & 1.94 & 2.36\\
 & Default & 98.0 & 2.73 & 3.06 & 96.6 & 2.05 & 2.43\\
 & Twice & 98.1 & 2.85 & 3.14 & 97.4 & 2.15 & 2.49\\
 & Four times & 98.2 & 2.88 & 3.20 & 97.0 & 2.20 & 2.56\\
Parallel trends holds & Half & 99.9 & 1.21 & 1.26 & 99.9 & 0.60 & 0.63\\
 & Default & 99.9 & 1.27 & 1.33 & 100.0 & 0.64 & 0.67\\
 & Twice & 99.9 & 1.30 & 1.37 & 100.0 & 0.66 & 0.69\\
 & Four times & 99.9 & 1.31 & 1.39 & 100.0 & 0.66 & 0.70\\
\bottomrule
\end{tabular}
\end{table}

When standard errors are much smaller than the pre-treatment changes, the default prior expects little shared drift, and coverage under a common drift can
fall below 90\%. We then recommend checking the results with a wider prior. In the fracking application, scales up to ten times larger leave the results practically unchanged.

\subsection{Estimated covariance}

The model takes the covariance matrix of the estimates as given, while in practice it is estimated. We generate unit-level
data in which errors are correlated over time within a unit, with a correlation of 0.5 between adjacent periods. The smallest
cohort has 20 units and the largest has 320. The covariance matrix is estimated from the variation across units.
Table~\ref{tab:cov} shows that this makes almost no difference.

\begin{table}[ht]
\centering
\caption{Estimated covariance matrix, credible ATT}
\label{tab:cov}
\small
\begin{tabular}{llcccccc}
\toprule
& & \multicolumn{3}{c}{Noise 0.5} & \multicolumn{3}{c}{Noise 0.25}\\
\cmidrule(lr){3-5}\cmidrule(lr){6-8}
Design & Covariance & Coverage & Width & Score & Coverage & Width & Score\\
\midrule
Random mix & Known & 97.5 & 2.21 & 2.48 & 96.4 & 1.53 & 1.89\\
 & Estimated & 97.7 & 2.22 & 2.52 & 96.8 & 1.55 & 1.91\\
Early cohorts worse & Known & 97.3 & 2.46 & 2.81 & 96.6 & 1.91 & 2.25\\
 & Estimated & 97.3 & 2.52 & 2.87 & 96.5 & 1.92 & 2.27\\
\bottomrule
\end{tabular}
\end{table}

\subsection{Effects that differ}

Table~\ref{tab:diff} repeats six designs with effects drawn for each cohort from a standard normal distribution. The credible
ATT and the ATT are then different numbers, and each interval is judged against its own target. The other three designs are
not included. In them the size of violations before treatment is random or does not match the size after it, so the true
weights are not clearly defined. When parallel trends holds, more precise data widen the gap between the two intervals. In an additional run
with noise of 0.1, the median width is 0.38 for the credible ATT and 0.25 for the ATT.

\begin{table}[ht]
\centering
\caption{Effects that differ across cohorts}
\label{tab:diff}
\small
\begin{tabular}{llcccc}
\toprule
& & \multicolumn{2}{c}{Coverage (\%)} & \multicolumn{2}{c}{Median width}\\
\cmidrule(lr){3-4}\cmidrule(lr){5-6}
Design & Noise & Credible ATT & ATT & Credible ATT & ATT\\
\midrule
Early cohorts worse & 0.5 & 97.1 & 93.4 & 2.88 & 4.23\\
 & 0.25 & 97.4 & 94.2 & 2.17 & 3.95\\
Uneven & 0.5 & 98.5 & 97.6 & 3.18 & 3.57\\
 & 0.25 & 98.4 & 95.9 & 2.37 & 3.09\\
Alike & 0.5 & 98.2 & 98.0 & 3.17 & 3.17\\
 & 0.25 & 97.8 & 97.7 & 2.76 & 2.77\\
Common drift, changing & 0.5 & 95.4 & 95.3 & 3.64 & 3.66\\
 & 0.25 & 94.1 & 94.3 & 3.30 & 3.32\\
Common drift, steady & 0.5 & 95.7 & 95.4 & 3.56 & 3.56\\
 & 0.25 & 92.8 & 92.5 & 3.02 & 3.02\\
Parallel trends holds & 0.5 & 100.0 & 100.0 & 1.31 & 1.27\\
 & 0.25 & 100.0 & 100.0 & 0.72 & 0.64\\
\bottomrule
\end{tabular}
\end{table}

\subsection{Steady drifts}
\label{sec:steady}

This section studies the extension in \eqref{eq:steady}, in which a share $\rho$ of the variance of a cohort's own violations comes
from a steady drift. Under this extension the error in an average with weights $a_g$ has variance
\begin{equation}
\text{Var}\big(B_h(a)\big)=(h+1)\,\kappa^2+(h+1)(1+\rho h)\sum_g a_g^2\sigma_g^2 .
\end{equation}
This is \eqref{eq:prop1} when $\rho=0$. The prior on $\rho$ gives equal probability to the values $0,0.05,\dots,0.95$, and all other
priors are unchanged. Appendix~\ref{sec:sampler} describes how the sampler changes.

Table~\ref{tab:steady} compares the two versions. In the first design each cohort has own violations of variance one, and 80\% of this variance is a
steady drift. The other designs are those of Section~\ref{sec:sim}. With steady own drifts, the extension makes intervals for the credible ATT 25 to 31\% shorter
and raises coverage in the third period. It also helps when all cohorts share a steady drift, because such a drift appears in every
cohort. When there is no steady drift, intervals are at most 4\% wider and coverage is about the same.

\begin{table}[ht]
\centering
\caption{Allowing for steady drifts, credible ATT}
\label{tab:steady}
\small
\begin{tabular}{llcccccc}
\toprule
& & \multicolumn{2}{c}{Coverage (\%)} & \multicolumn{2}{c}{Coverage, third} & \multicolumn{2}{c}{Median width}\\
\cmidrule(lr){3-4}\cmidrule(lr){5-6}\cmidrule(lr){7-8}
Design & Noise & Main & Extended & Main & Extended & Main & Extended\\
\midrule
Steady own drifts & 0.5 & 98.0 & 98.8 & 97.1 & 99.1 & 3.42 & 2.55\\
 & 0.25 & 95.7 & 98.8 & 93.6 & 98.9 & 2.74 & 1.88\\
Common drift, steady & 0.5 & 95.0 & 95.6 & 93.9 & 95.5 & 3.49 & 3.39\\
 & 0.25 & 91.8 & 94.5 & 89.4 & 93.9 & 2.91 & 2.79\\
\midrule
Early cohorts worse & 0.5 & 97.3 & 97.3 & 97.0 & 97.2 & 2.81 & 2.92\\
 & 0.25 & 96.8 & 97.0 & 97.0 & 97.2 & 2.06 & 2.13\\
Uneven & 0.5 & 98.2 & 98.0 & 98.2 & 98.1 & 3.10 & 3.18\\
 & 0.25 & 97.8 & 97.8 & 98.2 & 98.3 & 2.25 & 2.34\\
Alike & 0.5 & 98.4 & 98.2 & 98.7 & 98.7 & 3.13 & 3.24\\
 & 0.25 & 97.9 & 98.1 & 97.6 & 97.7 & 2.74 & 2.83\\
Parallel trends holds & 0.5 & 99.8 & 99.9 & 99.9 & 99.9 & 1.29 & 1.28\\
 & 0.25 & 100.0 & 99.9 & 100.0 & 100.0 & 0.63 & 0.64\\
\bottomrule
\end{tabular}

\medskip
\begin{minipage}{.88\textwidth}\footnotesize Coverage and width refer to the average over the three treated periods. ``Coverage, third'' is the
coverage in percent for the third treated period.\end{minipage}
\end{table}

\subsection{Averaged pre-trends}

The same model gives the interval for the ATT, so we also compare it with methods that average the pre-trends over cohorts
first and then learn the size of violations from the average, with the same type of prior. One uses all years, and the other
uses only the two years that every cohort shares. Table~\ref{tab:main} reports six designs, with 1,000 datasets per case.

\begin{table}[ht]
\centering
\caption{Intervals for the ATT and averaged pre-trends}
\label{tab:main}
\small\setlength{\tabcolsep}{4.5pt}
\begin{tabular}{llcccccccc}
\toprule
& & \multicolumn{4}{c}{Coverage (\%)} & \multicolumn{4}{c}{Median width}\\
\cmidrule(lr){3-6}\cmidrule(lr){7-10}
Design & Noise & Ours & \shortstack{Avg.\\all} & \shortstack{Avg.\\shared} & Usual & Ours & \shortstack{Avg.\\all} & \shortstack{Avg.\\shared} & Usual\\
\midrule
Random mix & 0.5 & 97.7 & 96.3 & 98.1 & 60.1 & 2.66 & 2.50 & 2.92 & 0.90\\
 & 0.25 & 96.1 & 94.6 & 93.6 & 37.2 & 2.12 & 2.23 & 2.23 & 0.45\\
Parallel trends holds & 0.5 & 99.9 & 99.9 & 100.0 & 95.6 & 1.27 & 1.21 & 2.16 & 0.90\\
 & 0.25 & 99.9 & 99.8 & 100.0 & 94.6 & 0.62 & 0.60 & 1.09 & 0.45\\
Early cohorts worse & 0.5 & 94.5 & 85.3 & 95.2 & 38.9 & 3.72 & 2.89 & 4.47 & 0.89\\
 & 0.25 & 93.3 & 82.4 & 90.5 & 23.1 & 3.57 & 2.54 & 3.88 & 0.45\\
Common drift, changing & 0.5 & 95.4 & 93.9 & 94.3 & 40.0 & 3.70 & 3.88 & 4.30 & 0.91\\
 & 0.25 & 94.0 & 96.0 & 89.8 & 22.5 & 3.33 & 3.82 & 3.88 & 0.45\\
Common drift, steady & 0.5 & 95.7 & 94.2 & 94.5 & 28.4 & 3.51 & 3.72 & 4.12 & 0.90\\
 & 0.25 & 91.5 & 92.4 & 89.3 & 14.6 & 2.98 & 3.49 & 3.60 & 0.45\\
Violations double & 0.5 & 84.0 & 81.6 & 84.1 & 33.1 & 3.17 & 3.34 & 3.37 & 0.90\\
 & 0.25 & 77.4 & 79.8 & 71.9 & 15.7 & 2.79 & 3.17 & 2.72 & 0.45\\
\bottomrule
\end{tabular}

\medskip
\begin{minipage}{.94\textwidth}\footnotesize ATT averaged over three treated periods, 1,000 datasets per row. ``Avg.\ all'' and
``Avg.\ shared'' average the pre-trends over cohorts first, using all years or the two years that all cohorts
share.\end{minipage}
\end{table}

In the random mix, averaging over all years does well and has about the same width as our interval. It misleads when the
early cohorts have large violations, because the averaged pre-trend is then dominated by the calm late cohorts. Intervals
based on all years cover the ATT 85.3\% and 82.4\% of the time. Ours cover it 94.5\% and 93.3\%, and are 29\% and 41\% wider because
the uncertainty is in fact larger. Using only the shared years gives 95.2\% and 90.5\%, since two changes are little to
learn from. When cohorts drift together, averaging over all years covers 92 to 96\% of the time, as does our interval, because a
shared drift shows up in the average. Averaging does better when cohorts follow steady trends in opposite
directions that largely cancel. In a further design of this kind both methods cover the ATT about 98\% of the time or more, and averaging gives intervals 5 to 20\% shorter.

\section{Additional Estimates}
\label{sec:appB}

\subsection{Results over five years}

Table~\ref{tab:frob5} repeats Table~\ref{tab:frob} for the first five treated years. As a further comparison, when the pre-trends are first averaged over cohorts, the interval for the ATT runs from 0.06 to 0.99 over three years and from 0.41
to 1.54 over five. These intervals are slightly lower and wider than ours in Table~\ref{tab:frack}.

\begin{table}[ht]
\centering
\caption{Other choices, first five years}
\label{tab:frob5}
\small\setlength{\tabcolsep}{7pt}
\begin{tabular}{lccc}
\toprule
& ATT & Credible ATT & Difference\\
\midrule
Main results & $[0.59,\,1.59]$ & $[0.03,\,1.15]$ & $[-1.06,\,-0.04]$\\
\addlinespace
Panel starts in 1985 & $[0.56,\,1.66]$ & $[-0.11,\,0.89]$ & $[-1.28,\,-0.26]$\\
Panel starts in 1995 & $[0.54,\,1.64]$ & $[-0.03,\,1.15]$ & $[-1.14,\,-0.02]$\\
Population series of \citet{bartik2019} & $[0.75,\,1.81]$ & $[0.01,\,1.24]$ & $[-1.29,\,-0.11]$\\
Clustered by state & $[0.75,\,2.00]$ & $[-0.12,\,1.20]$ & $[-1.49,\,-0.32]$\\
Steady drifts allowed & $[0.43,\,1.48]$ & $[0.02,\,1.14]$ & $[-0.93,\,0.08]$\\
\addlinespace
Without 2001 & $[0.60,\,1.62]$ & $[0.03,\,1.15]$ & $[-1.07,\,-0.07]$\\
Without 2003 & $[0.58,\,1.56]$ & $[0.05,\,1.17]$ & $[-1.01,\,-0.04]$\\
Without 2005 & $[0.59,\,1.64]$ & $[-0.03,\,1.14]$ & $[-1.15,\,-0.07]$\\
Without 2007 & $[0.41,\,1.43]$ & $[-0.08,\,1.03]$ & $[-0.98,\,0.01]$\\
Without 2008 & $[0.82,\,2.29]$ & $[0.57,\,2.15]$ & $[-0.72,\,0.31]$\\
Without 2009 & $[0.47,\,1.61]$ & $[-0.13,\,1.00]$ & $[-1.18,\,-0.14]$\\
Without 2010 & $[0.32,\,1.33]$ & $[-0.01,\,1.11]$ & $[-0.82,\,0.18]$\\
Without 2012 & $[0.67,\,1.73]$ & $[0.04,\,1.21]$ & $[-1.18,\,-0.09]$\\
\bottomrule
\end{tabular}

\medskip
\begin{minipage}{.86\textwidth}\footnotesize 95\% intervals in log points. The population series of \citet{bartik2019} ends in 2014, so the
2012 cohort is not included in that row.\end{minipage}
\end{table}

\subsection{Treatment moved earlier}

Table~\ref{tab:ffake} moves treatment earlier by three to eight years. The true effect is zero if population did not respond
before the potential for fracking became public. The tests use overlapping years and are not independent.

\begin{table}[!ht]
\centering
\caption{Treatment moved earlier}
\label{tab:ffake}
\small
\begin{tabular}{ccccc}
\toprule
Years earlier & Estimate & Usual & ATT & Credible ATT\\
\midrule
3 & 0.50 & $[-0.16,\,1.16]$ & $[-0.31,\,0.61]$ & $[-0.49,\,0.59]$\\
4 & 0.69 & $[0.07,\,1.31]$$^{*}$ & $[-0.12,\,0.76]$ & $[-0.40,\,0.58]$\\
5 & 0.23 & $[-0.33,\,0.79]$ & $[-0.36,\,0.43]$ & $[-0.58,\,0.45]$\\
6 & 0.20 & $[-0.39,\,0.79]$ & $[-0.28,\,0.50]$ & $[-0.36,\,0.71]$\\
7 & 0.17 & $[-0.37,\,0.71]$ & $[-0.30,\,0.53]$ & $[-0.32,\,0.69]$\\
8 & $-0.19$ & $[-1.03,\,0.65]$ & $[-0.50,\,0.46]$ & $[-0.47,\,0.54]$\\
\bottomrule
\end{tabular}

\medskip
\begin{minipage}{.8\textwidth}\footnotesize Effects in log points, averaged over the first three years after the moved date, with
95\% intervals. The estimate and the usual interval are for the ATT. An asterisk marks intervals that exclude zero.\end{minipage}
\end{table}

\FloatBarrier
\section{Proof of Proposition 3}
\label{sec:proof}

Let $\theta$ collect $\kappa$ and the $\sigma_g$, and let $\xi=y-\tau$ be the vector of accumulated violations and sampling errors after treatment. The model gives a joint
distribution of $(\theta,x,\xi)$ that does not involve the effects $\tau$. Under the flat prior, the posterior of $\tau$ given $x$ and $y$ is the
distribution of $y-\tilde\xi$, where $(\tilde\theta,\tilde\xi)$ is a draw from the distribution of $(\theta,\xi)$ given $x$. Write $\tilde v$ for the weights at $\tilde\theta$. For
one period $h$, a posterior draw of $\text{ATT}_h$ is $\sum_g\omega_g(y_{gh}-\tilde\xi_{gh})$, and a draw of $\text{ATT}^{c}_h$ is $\sum_g\tilde v_g(y_{gh}-\tilde\xi_{gh})$. Averages over periods
are handled in the same way. All these distributions are continuous because the covariance matrix of the sampling errors is positive definite.

\medskip
\noindent\textit{Part (i).} The interval for $\text{ATT}_h$ contains the truth exactly when $\sum_g\omega_g\xi_{gh}$ lies between the 2.5th and the 97.5th percentile of its distribution given
$x$. This has probability 95\% for every $x$ and every $\tau$.

For the credible ATT, let the effects be independent and uniform on $[-M,M]$. The exact posterior is then the one under the flat prior, conditional on every element of $y-\tilde\xi$
lying in $[-M,M]$. Let $p_M(x,y)$ be the probability under the flat prior that this fails. Conditioning on an event that fails with probability $p$ changes the
probability of any other event by at most $p$. The interval has probability 95\% under the flat prior, so its coverage differs from 95\% by at most the
mean of $p_M(x,y)$. This mean is the probability that some element of $\tau+\xi-\tilde\xi$ lies outside $[-M,M]$. Since $\tau/M$ is uniform on $[-1,1]$ and the distribution of
$\xi-\tilde\xi$ does not depend on $M$, it tends to zero as $M$ grows.

\medskip
\noindent\textit{Part (ii).} Starting the panel earlier adds elements to $x$ and leaves the others as they are. Let $x_\infty$ be the infinite sequence. We first show that $x_\infty$ reveals $\theta$. The average over $t$ of
$x_{gt}^2$ minus its sampling variance has mean $\kappa^2+\sigma_g^2$. For two cohorts, the average over common distances from treatment of the product of their changes minus its sampling covariance has mean
$\kappa^2$. The eigenvalues of the covariance matrix of $x$ given $\theta$ are bounded, because those of $\Sigma_{xx}$ are and those of $\Omega$ are at most $G\kappa^2+\max_g\sigma_g^2$. The changes are normal, so
the variance of each average is at most twice the square of this bound divided by the number of terms. The averages therefore converge in probability to their means for every $\theta$, and hence also when $\theta$ is
drawn from its prior. Along a subsequence they converge with probability one, so $\theta$ is a function of $x_\infty$ with probability one.

By the martingale convergence theorem, the distribution of $(\theta,\xi)$ given the first part of the sequence converges weakly, with probability one, to its distribution given $x_\infty$. In that
limit $\theta$ is known and $\xi$ is normal. Its covariance matrix is positive definite, because the violations after treatment are independent of $x_\infty$ given $\theta$ and every $\sigma_g$ is positive. The convergence holds with probability one under the joint distribution, and hence for all $\theta$ outside a set of prior probability
zero. The weights are bounded and continuous in $\theta$ at positive sizes, so their posterior means converge to the true $v_g$. For given $y$, the draw $\sum_g\tilde v_g(y_{gh}-\tilde\xi_{gh})$ is a continuous function of $(\tilde\theta,\tilde\xi)$ at positive sizes. Its percentiles
converge to those of $\sum_g v_g(y_{gh}-\tilde\xi_{gh})$ with the true weights. In the limit the interval contains the truth exactly when $\sum_g v_g\xi_{gh}$ lies between the 2.5th and the 97.5th percentile of its
distribution given $x_\infty$, which has probability 95\% for every $\tau$. The truth equals an endpoint of the limiting interval with probability zero, so the coverage converges to 95\%. The argument for $\text{ATT}_h$ is the same with $\omega_g$ in the place of $v_g$.

\medskip
\noindent\textit{Part (iii).} Let $\delta$ be the vector of pre-treatment violations. Given $\delta$, the estimates $x=\delta+\varepsilon$ carry no further information about $\theta$. By the law of total variance,
\begin{equation}
E\left[\text{Var}(v_g\mid x)\right]\geq E\left[\text{Var}(v_g\mid x,\delta)\right]=E\left[\text{Var}(v_g\mid\delta)\right].
\end{equation}
The right side does not depend on sampling error. It is positive because the weights vary under the prior when $G\geq2$, and the
likelihood of $\delta$ is positive at all positive sizes, so they also vary under the posterior given $\delta$.

For the width, consider a posterior draw of either effect given $x$, $y$, $\tilde\theta$ and the draw of the sampling errors. The violations after treatment are new draws that do not depend on $x$, so the draw is normal. By Proposition 2 its variance
is at least $V(\tilde\theta)=(h+1)(\kappa^2+\min_g\sigma_g^2/G)$ evaluated at $\tilde\theta$, because the squares of weights that sum to one add up to at least $1/G$. For an average over periods, the factor $h+1$ is replaced by a number that is at least one. The density of a normal variable with variance $V$ is at most
$(2\pi V)^{-1/2}$. An interval of width at most $\ell$ therefore contains the draw with conditional probability at most $\min\{1,\ell\,(2\pi V(\tilde\theta))^{-1/2}\}$. The interval has posterior probability 95\%. Averaged over
datasets, $\tilde\theta$ has the prior distribution, and so
\begin{equation}
0.95\,P(\text{width}\leq\ell)\leq E\left[\min\left\{1,\frac{\ell}{\sqrt{2\pi V(\theta)}}\right\}\right],
\end{equation}
where the expectation is over the prior of $\theta$. The right side divided by 0.95 is $\beta(\ell)$. It does not depend on sampling error or on the effects, and it tends to zero with $\ell$ because $V(\theta)$ is
positive with probability one. \hfill$\square$

\end{document}